\documentclass[pra,twocolumn,showpacs,nofootinbib,superscriptaddress,floatfix]{revtex4-1}
\usepackage{graphicx}% Include figure files
\usepackage{dcolumn}% Align table columns on decimal point

\usepackage{braket}
\usepackage{overpic} % Image in image
\usepackage[caption=false]{subfig}
\usepackage{multirow}
\usepackage{bm}% bold math
\usepackage{comment}
\usepackage{amsmath,amscd,amssymb,color,amsfonts}
\usepackage{epstopdf}
\usepackage{float}
\usepackage{hyperref}
\usepackage{enumerate}

\usepackage{ulem}
\usepackage{xcolor}
\usepackage{mathtools}
\usepackage{afterpage}
\usepackage{ulem}
\usepackage{array}
\usepackage[T1]{fontenc}
\newcommand{\RNum}[1]{\uppercase\expandafter{\romannumeral #1\relax}}
\newcolumntype{P}[1]{>{\centering\arraybackslash}p{#1}}
\newcommand\T{\rule{0pt}{2.6ex}}       % Top strut
\begin{document}
\title{Quantum Metrology with Weighted Graph States 
under Imperfect Preparation and Parameter Encoding}
\author{Jorawar Singh$^{\#}$}
\email{ph19023@iisermohali.ac.in}
\affiliation{Department of Physical Sciences, Indian
Institute of Science Education \& 
Research Mohali, Sector 81 SAS Nagar, 
Manauli PO 140306 Punjab India.}
\author{Chandan Mahto$^{\#}$}
\email{chandanmahto@iisermohali.ac.in}
\affiliation{Department of Physical Sciences, Indian
Institute of Science Education \& 
Research Mohali, Sector 81 SAS Nagar, 
Manauli PO 140306 Punjab India.}
\author{Shaileyee Bhowmick}
\email{ph23020@iisermohali.ac.in}
\affiliation{Department of Physical Sciences, Indian
Institute of Science Education \& 
Research Mohali, Sector 81 SAS Nagar, 
Manauli PO 140306 Punjab India.}
\author{Arvind}
\email{arvind@iisermohali.ac.in}
\affiliation{Department of Physical Sciences, Indian
Institute of Science Education \& 
Research Mohali, Sector 81 SAS Nagar, 
Manauli PO 140306 Punjab India.}

\begin{abstract}
The metrological sensitivity of a quantum probe depends on
its prepared correlations and the interaction that encodes
the unknown parameter. Weighted graph states provide a
tunable family of probes in which graph connectivity and
interaction weights determine these correlations. We
investigate the quantum Fisher information (QFI) of star,
complete, and ladder weighted graph states under ideal and
imperfect preparation and encoding. The parameter is encoded
through unitary transformations generated by sums of local
$\sigma_{x}$ and $\sigma_{y}$ Pauli operators, with the two
encoding directions considered separately. We take uniform
edge weights as the target preparation and model preparation
imperfections using graph edge removal and random weights
sampled from prescribed intervals. For encoding, we compare
coupling the parameter to all qubits with coupling it to
only a subset, with the uncoupled qubits remaining part of
the full probe state. This formulation distinguishes changes
in the prepared state from changes in the encoding
generator. We evaluate how these imperfections affect QFI
across the three graph families and the two encoding
directions. Our analysis examines the interplay between
graph structure, preparation imperfections, and incomplete
encoding to determine the parameter sensitivity of weighted
graph probes.
\end{abstract}
\maketitle

\begingroup
\renewcommand{\thefootnote}{$\#$}
\footnotetext{Both of the authors have contributed equally to this work.}
\endgroup

\section{Introduction} \label{sec:intro}
Quantum metrology investigates the 
possibility of achieving  an advantage over a classical
setup in the  estimation of unknown parameters using
a quantum probe ~\cite{Helstrom_1969, Vittorio_2004}. Quantum
mechanics offers new avenues for enhancing measurement
sensitivity through the use of nonclassical resource
states, such as squeezed
states~\cite{Caves_2017, Winelanf_1992, Ma_2009,
Hyllus_2010, Rozema_2014} and  NOON states in
interferometric setting~\cite{Hwang_2002, Resch_2007,
Israel_2014}. Nonlinear interactions can enable precision
scaling beyond the Heisenberg limit even in the absence of
entanglement~\cite{Alfrendo_2004, Boixo_2007, Roy_2008,
Boixo_Entanglement_2007, Napolitano_2011}. The ability of
quantum metrological protocols to retain a precision
advantage in the presence of noise has also been
investigated~\cite{Escher_2011, Chin_2012, Mathew_2021}.
Under suitable encoding conditions, quantum probes can
exhibit sensitivity beyond classical benchmarks 
for fixed resources. This possibility has motivated
extensive research in this subdomain of quantum
information science~\cite{Ghosh_2026,
Toth_2014,Montenegro_2025, Degen_Review_2017}, with
applications including gravitation wave
detection~\cite{Schnabel_2010, Danilishin_2012,
Adhikari_2014}, atomic clocks~\cite{Derevianko_2010,
Ludlow_2015}, quantum imaging~\cite{Kolobov_1999,
Dowling_2015}, quantum biology~\cite{Taylor_2016}.

The standard quantum limit (SQL) defines the precision bound
for parameter estimation using $N$ independent, 
uncorrelated 
quantum probes, with the estimation uncertainty scaling
 as $1/\sqrt{N}$.
 The sensitivity of a quantum probe depends on its response
to the interaction that encodes the unknown parameter.
Entanglement can enhance this response beyond the SQL limit,
but its presence alone does not guarantee a metrological 
advantage. The
relevant sensitivity is determined jointly by the probe
state and the encoding  process.  Quantum Fisher information
(QFI) quantifies this dependence and provides a theoretical
upper bound on parameter estimation precision via the
Cramer-Rao(CR)  bound. For uniformly coupled qubits under
local unitary encoding, suitable entangled states can
increase the QFI beyond the SQL limit, thereby achieving the
tighest CR bound~\cite{Toth_2014}.  QFI therefore provides a
basis for characterizing metrological potential and its
robustness to imperfect control.  

Weighted graph states offer a structured family of
multipartite quantum states for exploring metrological
advantage for
both imperfect state preparation and imperfect
encoding, where QFI can be calculated and 
tuned~\cite{Hartmann_2007, Hein_2006}. In the graph
setting,
each graph vertex
represents a qubit, and each edge specifies a
{\it Controlled-phase} interaction between the qubits on the
connecting vetices. The edge weights introduce
continuous preparation parameters alongside the different
graph connections. Both the
interaction pattern and the
accumulated weights determine the resulting non-classical
correlations in the corresponding graph 
state~\cite{Chandan_2022}. The same preparation
framework accommodates uniform and nonuniform interaction
weights, thereby,
providing a natural description of
coherent weight errors in the entangling gates. The graph
state has been widely investigated in various quantum
information processing applications including quantum
metrology~\cite{Hein_2006, Raussendorf_2001,
Raussendorf_2003, Briegel_2009, Chandan_2006, 
Akanksha_Arvind_Kavita_2023, Xue_2012, Shettell_2020}. 

Previously, studies have established the relevance of 
graph states to quantum metrology. Xue investigated spin 
squeezing in weighted graph states and its response to
decoherence~\cite{Xue_2012}. Shettell and Markham
characterized the QFI of standard graph states and
identified useful graph families under specified noise
processes~\cite{Shettell_2020}. These developments 
motivate further investigation of how weighted connectivity 
and encoding direction affect sensitivity under ideal and
imperfect conditions.

Preparation errors and incomplete encoding affect different
elements of the parameter estimation model.
While, deviations in
the edge weights modify the probe state and its
correlations, the incomplete encoding changes the 
generator by restricting the parameter dependent interaction 
to a subset of qubits. The resulting QFI consequently 
depends on both the prepared state and the active encoding 
sites. For pure probes under unitary encoding, QFI is 
proportional to the
variance of the encoding generator. Encoding generator is
the Hamiltonian which, via its action, encodes the 
information regarding the parameter
to be estimated, into the probe state.
Comparing Pauli-$\sigma_{x}$ and Pauli-$\sigma_{y}$ 
encodings therefore reveals how fluctuations along different 
spin directions contribute to parameter sensitivity.

In this Paper, we investigated the QFI of star, complete,
and ladder weighted graph states under separate
Pauli-$\sigma_{x}$ and Pauli-$\sigma_{y}$ encodings. We
compare ideal preparation with uniform edge weights against
imperfect preparation modeled by edge removal and random
weights sampled from prescribed intervals. We also compare
complete encoding, in which all qubits acquire the
parameter, with incomplete encoding, in which a subset
remains uncoupled to it. These comparisons allow us to
evaluate how graph structure and encoding direction
influence the response of QFI to preparation errors and
incomplete parameter encoding.

For complete weighted graphs, we achieve the highest QFI,
reaching the Heisenberg limit $\mathcal{F}=N^2$ with
$\sigma_y$ encoding at the standard graph state weight.
However, this comes with lower error tolerance for other
weights. In contrast, the star weighted graph shows
remarkable robustness against errors away from the standard
graph state while maintaining good metrological performance
with $\sigma_x$ encoding over a broad parameter range. For
the ladder weighted graph case, despite lower overall QFI
values, it displays unique resilience properties where edge
removal can even enhance sensitivity in certain ranges of
weights. Since imperfections and control errors are
unavoidable in practical quantum systems, our results can
guide the design of quantum probes that retain enhanced
parameter sensitivity under imperfect state preparation and
encoding.

The structure of this Paper as follows. In the next Section
we will discuss the theoretical background of QFI and
weighted graph states that we investigated in detail. In
Section~\ref{sec:using_graph_states} we will discuss the QFI
analytical results of different weighted graph states and
explain the results with its advantages with numerical
analysis. In Section~\ref{sec:imperfections} we will discuss
how imperfect state preparation and encoding can effect the
QFI. We close in Section~\ref{conclusion} with concluding
remarks and future outlook.
%%%%%%%%%%%%%%%%%%%%%%%%%%%%%%%%%%%%%%%%%%%%%%%%
\section{Quantum Metrology and Weighted Graph States}
\label{sec:metrology_and_graph}
The central idea of quantum metrology is to encode an
unknown physical parameter into a quantum state through a
unitary evolution dependent on that parameter. The encoded
state becomes sensitive to  small variations of the
parameter, and degree of this sensitivity determines the
ultimate precision that can be achieved in a given metrology
scheme.  Consequently, the fundamental problem in quantum
metrology is not only the estimation of the unknown
parameter itself, but also the identification of quantum
states whose evolution exhibits the largest possible
sensitivity to the parameter variations.

Consider an arbitrary pure quantum state $|\psi\rangle$,
which serves as the initial state for the quantum probe. 
The objective of quantum metrology is to estimate an 
unknown parameter $\theta$ that is encoded into the probe 
state through a unitary evolution generated by a Hermitian
operator $H$. The parameter encoding unitary is given by

\begin{equation}
U(\theta)=e^{-i\theta H},
\label{eq:encoding}
\end{equation}

where $H$ is the generator of the unitary transformation.
After the encoding process, the probe state evolves to

\begin{equation}
|\psi(\theta)\rangle
=
U(\theta)|\psi\rangle
=
e^{-i\theta H}
|\psi\rangle.
\label{eq:encodedstate}
\end{equation}

Eq.~(\ref{eq:encodedstate}) forms the basis of quantum
parameter estimation, as all information about the unknown
parameter is imprinted onto the quantum state through the
unitary evolution. The Hermitian operator $H$, referred to
as the generator of the parameter encoding process, 
governs the dynamics of the quantum state and determines its
sensitivity to variations in the parameter $\theta$.
Physically, the generator represents the observable that
couples the probe system to the external field or physical
interaction being estimated. Consequently, different
metrological tasks are characterized by different choices of
the generator. For example, magnetic-field estimation is
typically associated with collective spin operators,
frequency estimation is generated by the system Hamiltonian,
while optical phase estimation is described by the
photon-number operator. Therefore, the choice of the
generator plays a central role in determining the
metrological sensitivity and ultimately the precision
achievable in a quantum estimation protocol.
For an $N$-qubit system, the most common generators are
the collective spin operators,
\begin{equation}
H_{\mu}= \frac{1}{2} \sum_{i=1}^{N} \sigma_{\mu}^{i},
\qquad \mu=x,y,z,
\label{eq:collective}
\end{equation}

where $\sigma_{\mu}^{i}$ denotes the Pauli operator acting
on the $i$-th qubit.
In this Paper, we consider parameter encoding through the
collective spin operator. The collective generator $H_{\mu}$
corresponds to a uniform rotation of every qubit about the
$\mu$-axis of the Bloch sphere. Such collective rotations
naturally arise when all qubits interact identically with an
external global control, making them one of the standard
parameter encoding mechanisms in quantum metrology. 
Throughout this work, the unknown parameter is encoded
through a collective rotation generated by $H_{\mu}$. We
examine the two possible rotation axes $(\mu\in\{x,y\})$ to
determine which generator yields the highest sensitivity for
parameter estimation.

The maximum precision achievable in a quantum metrology 
protocol is determined by the Quantum Fisher
Information (QFI).
The QFI quantifies how much a quantum
state changes under an
infinitesimal variation of the encoded parameter.
Consequently, the QFI measures the intrinsic sensitivity of
a quantum state to the parameter being estimated. For a
family of pure states that undergo unitary parameter
encoding, the QFI is defined 
as~\cite{Braunstein_QFI_1996,Toth_2014}:

\begin{equation}
\mathcal{F}
=
4
\left(
\langle
H^2
\rangle
-
\langle
H
\rangle^2
\right)
=
4(\Delta H)^2,
\label{eq:variance}
\end{equation}
where, $\Delta H $ is the variance of the generator. The
Eq.~(\ref{eq:variance}) provides an important physical
interpretation of the QFI. For pure state $\ket{\psi}$ and the
collective spin generator the above equation 
reduces to:
\begin{equation}
\mathcal{F}(\psi)=\sum_{i,j=1}^{N}
\text{Tr}(\sigma_{\mu}^{i} \sigma_{\mu}^{j} \ket{\psi})-
\text{Tr}(\sigma_{\mu}^{i}\ket{\psi})
\text{Tr}(\sigma_{\mu}^{j}\ket{\psi}).
\end{equation}

The metrological usefulness of a quantum state is entirely
determined by the quantum fluctuations of the generator
responsible for the parameter encoding. A state
possessing a larger generator variance experiences a larger
change under an infinitesimal variation of the parameter and
therefore contains more information about the unknown
parameter. Consequently, maximizing the variance of the
generator is equivalent to maximizing the QFI. For an $N$-
qubit probe, the attainable quantum Fisher information $
\mathcal{F}$ depends on both the probe state and the 
parameter encoding Hamiltonian.  Under a linear
collective rotation generated by all fully separable states
we have  $\mathcal{F}\leq N$, the
benchmark associated with the
standard quantum limit (SQL). For a linear 
unitary encoding scheme, entanglement is necessary to
exceed this bound, and suitably prepared entangled states
can attain $\mathcal{F}= N^{2}$, corresponding to the
Heisenberg limited scaling.

Here we have investigated QFI for different
class of weighted graph states.
Weighted graph states describe multiqubit systems prepared
through pairwise {\it Controlled-phase} interactions. Their
construction connects the structure of a graph with the
correlations of a quantum state. Consider a simple
undirected graph $G=(V,E)$, where $V=\{1,\ldots,N\}$ labels
the qubits and $E$ specifies the interacting pairs. Each
qubit is initially prepared in the state
$|+\rangle=(|0\rangle+|1\rangle)/\sqrt{2}$. A
{\it Controlled-phase} gate is then applied to each pair 
connected
by an edge. The resulting weighted graph state is
given by:
\begin{equation}
|G\rangle = \prod_{\{i,j\}\in E}
U(\varphi_{ij})\,|+\rangle^{\otimes N},
\end{equation}
Where $\varphi_{ij}$ denotes edge of the graph with weights.
The unitary operator 
$U(\varphi_{ij})=\operatorname{diag}(1,1,1,e^{i\varphi_{ij}})$
is the {\it Controlled-phase} gate,
where all $\varphi_{ij}$ are real. All gates commute with 
each other because they are diagonal in the 
computational basis. The
final state is therefore independent of their application
order within this ideal gate model. Standard graph states
are recovered when every edge weight equals $\pi$. Allowing
arbitrary weights extends this construction to continuously
tunable entangled states. 
%%%%%%%%%%%%%%%%%%%%%%%%%%%%%%%%%%%%%%%%%%%%%%%%%%%%%%%%%%%%%%%%%
\section{Quantum Metrology using Weighted Graph States}
\label{sec:using_graph_states}
We consider three families of weighted graph states,
namely the star, complete, and ladder graphs,
to investigate the influence of 
graph connectivity along with the weights
on  metrological sensitivity. These 
graph families provide distinct interaction structures 
within a common preparation framework. We assign  
equal weights $\varphi$ to all edges and examine
different encodings of the
parameter \(\theta\) through rotations about the
$\sigma_{x}$ and $\sigma_{y}$ directions.
Since the QFI is determined through the variance 
of the collective generator $H = \sum_{i} H_i$, we 
evaluate $\langle H_i\rangle$ and $\langle H_iH_j\rangle$ 
for each encoding direction, where $H_i=\sigma_\mu^i/2$, 
$\mu\in\{x,y\}$,
and $i,j\in\{1,\ldots,N\}$.
Finally, we obtain the analytical
expressions for the QFI as a function of $N$
and $\varphi$ for the three graph state families.
We examine  
how the QFI depends on the
preparation weights and system size across the three graph 
families and both parameter-encoding directions.
%%%%%%%%%%%%%%%%%%%%%%%%%%%%%%%%%%%%
\subsection{Star Graph}
\label{subsec:metrology_star}
\begin{figure}[h]
 \centering
  % The background image
  \begin{overpic}[width=\linewidth]{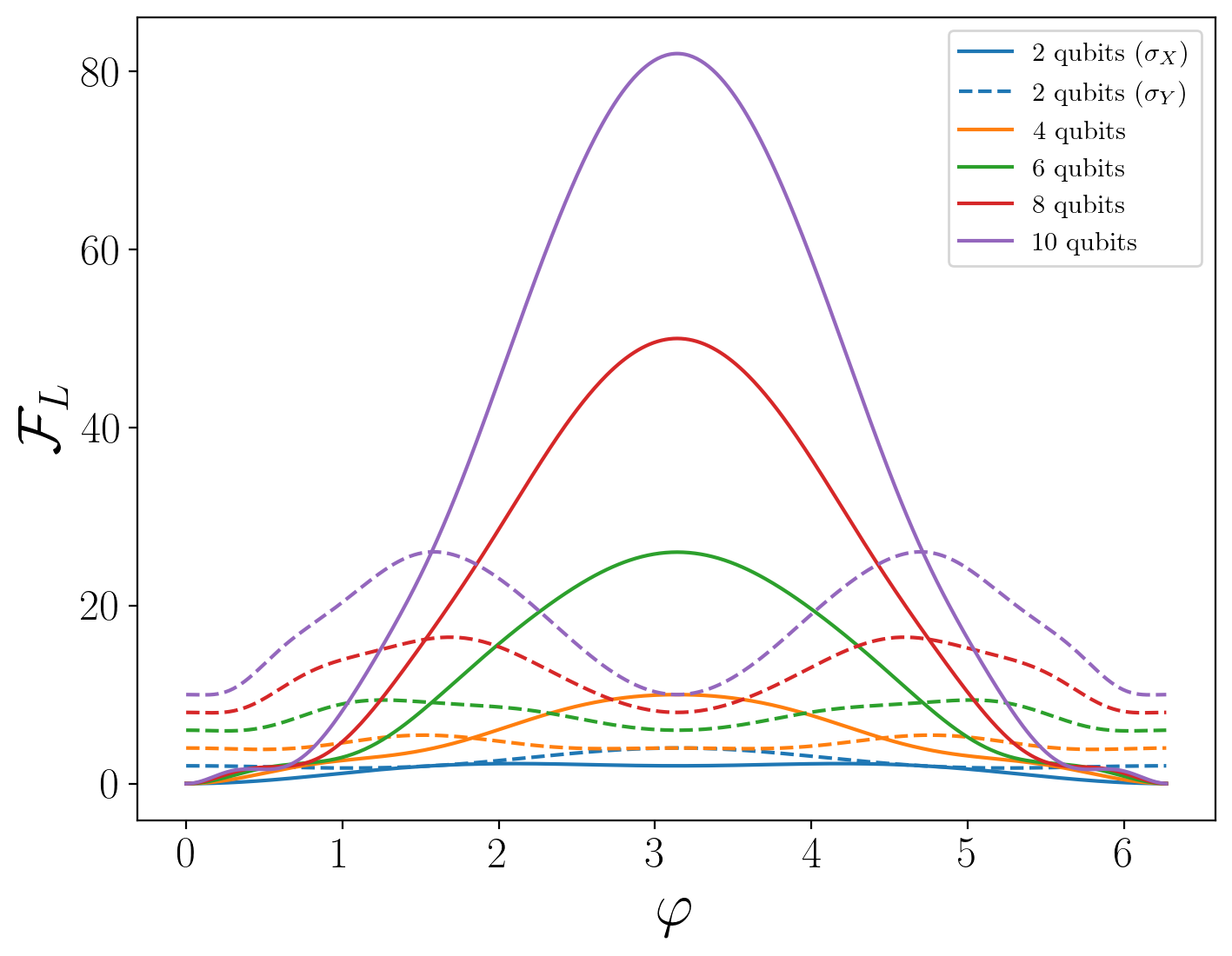}
   \put(13,47){\includegraphics[scale=0.15]{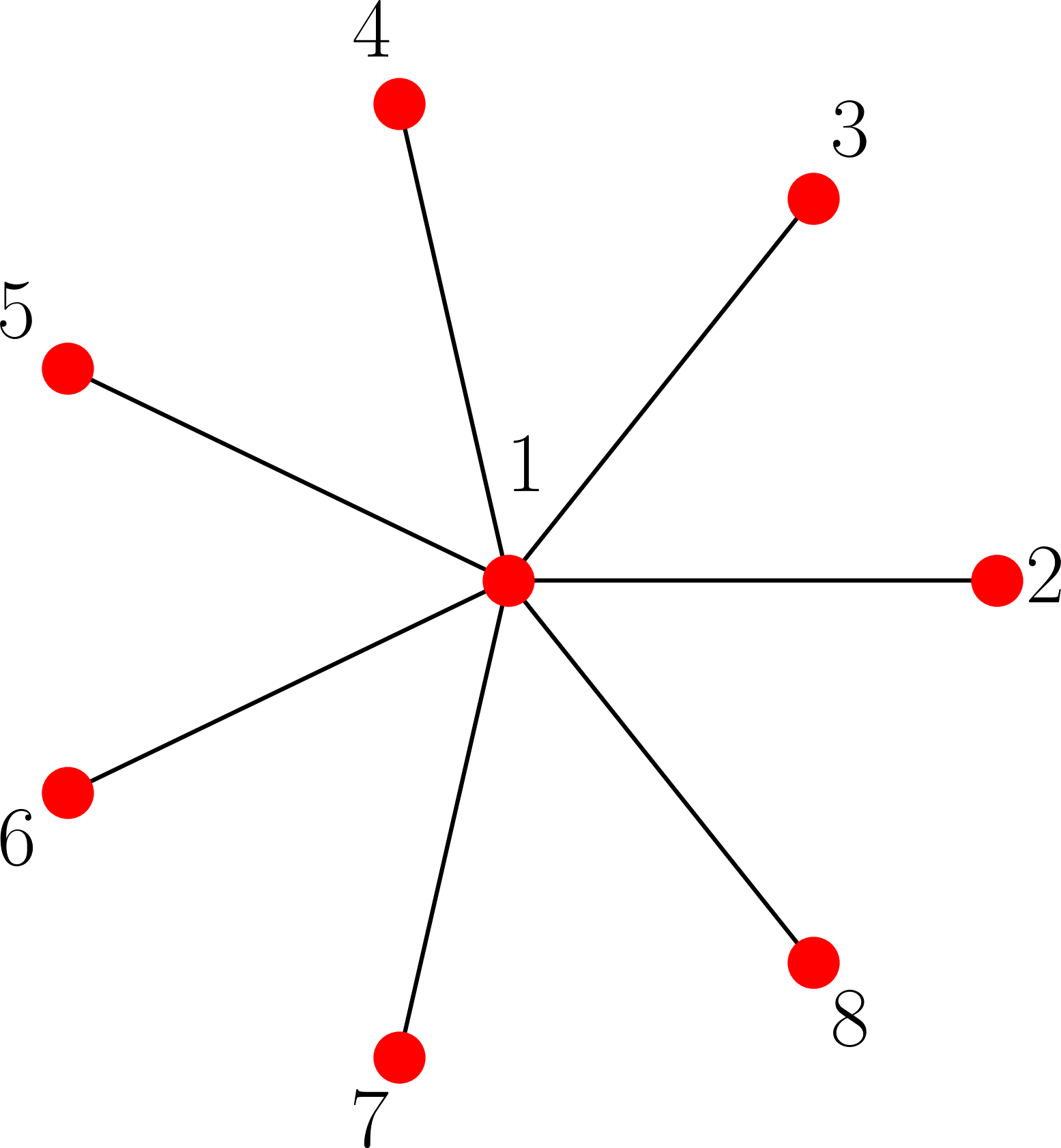}}
  \end{overpic}
  \caption{Quantum Fisher Information ($\mathcal{F}_{S}$) as
a function of $\varphi$ for star graph. Solid lines
correspond to  the $\sigma_x$ 
encoding and the dashed
lines  to the  $\sigma_y$ encoding.}
\label{fig:star_plot}
\end{figure}

The $N$-qubit star weighted graph state is constructed by
initializing all qubits in the product state
$|+\rangle^{\otimes N}$. {\it Controlled-phase} gates are 
then applied between a designated central qubit 
and each of the
$N-1$ peripheral qubits. This preparation defines a star
graph state, with each peripheral qubit coupled exclusively
to the central qubit. The example of 8-qubit star graph is
shown in FIG.~\ref{fig:star_plot}. The general $N$-qubit
star weighted graph can be described as,
\begin{equation}
|G_S\rangle = \prod_{j=2}^N U(\varphi_{1j})|+
\rangle^{\otimes N}.
\end{equation}

To evaluate the QFI of an $N$-qubit star weighted graph
state, we first calculate the single-qubit expectation
values $\langle \sigma_x^i \rangle$ and $\langle \sigma_y^i
\rangle$. The {\it Controlled-phase} gates commute with 
each other. 
Moreover, gates or edges acting exclusively
on qubits other than $i$ commute with the local operator
$\sigma_\mu^i$, where $\mu\in\{x,y\}$. These 
edges therefore do not
contribute to the expectation value. Consequently, the
$i$-th qubit contribution to the single qubit expectation
values is determined by the weights associated with 
number of edges on qubit $i$ (called the 
degree of vertex or qubit). For uniform edge weights, 
this dependence reduces
to the common weight $\varphi$ and the vertex degree.

The star graph contains two distinct classes of vertices,
the central vertex and the $N-1$ peripheral vertices. The
central qubit has degree $N-1$, whereas each peripheral
qubit has degree one.

For uniform weights, all peripheral
qubits are equivalent and share the same single qubit
expectation values. It is therefore sufficient to evaluate
these quantities for the central qubit and one
representative peripheral qubit. Their different degrees
enter the resulting expressions through the accumulated
contributions of the {\it Controlled-phase} gates. 
The expectation
values can be  written as: 
\begin{equation}
\langle{\sigma_{x}^{i}}\rangle = 
\begin{cases}
\frac{1}{2^{N-1}}[1+\sum_{k=1}^{N-1}\binom{N-1}{k
}\cos(k\varphi)],
& \text{if } i = 1 \\
\frac{1}{2}(1+\cos\varphi),  & \text{if } i \neq 1
\end{cases}
\end{equation}

\begin{equation}
     \langle{\sigma_{y}^{i}}\rangle = 
    \begin{cases}
        \frac{1}{2^{N-1}}\displaystyle\sum_{k=1}^{N-1}
        \binom{N-1}{k}\sin(k\varphi), & \text{if } i = 1 \\
        \frac{1}{2}\sin\varphi,  & \text{if } i \neq 1
    \end{cases}
\end{equation}

Where $i=1$ denotes the central qubit of star graph
as represented in the FIG~\ref{fig:star_plot}. To evaluate
the two-qubit contributions to the QFI, we calculate the
correlators $
\langle{\sigma_{x}^{i}}{\sigma_{x}^{j}}\rangle$ and
$\langle{\sigma_{y}^{i}}{\sigma_{y}^{j}}\rangle$. Since the
preparation gates commute, gates acting entirely outside the
selected pair cancel with their adjoints in these
expectation values as well. The remaining contributions
depend on the direct connection between the selected qubits
and their connections to other vertices. This dependence
includes whether their external neighbours are shared. For
uniform edge weights, the permutation symmetry of the
peripheral qubits reduces the calculation to two distinct
pair configurations, a central-peripheral pair and a pair of
distinct peripheral qubits.
A central-peripheral pair contains one direct edge, while the
central qubit is also connected to the remaining
$N-2$ peripheral qubits. These external $N-2$ number of
edges in central-peripheral pair qubits  
contribute to the expectation value through their
associated weights. Consequently, the pair correlators depend on 
both the direct interaction and the central qubit coupling to the 
rest of the graph.

Two peripheral qubits have no direct edge and share only the
central qubit as a common neighbour. Their correlators are
therefore independent of the number of additional peripheral
qubits. The resulting expectation values are
\begin{equation}
   \langle{\sigma_{x}^{i}}{\sigma_{x}^{j}}\rangle  = 
    \begin{cases}
        1, & \text{if } i=j\\
        \langle\sigma^1_x\rangle, & \text{if } i=1\text{ or }j=1 \\
        \frac{1}{4}(3+\cos2\varphi),  & \text{if } i\neq1\text{ and }j\neq1 \\
    \end{cases}
\end{equation}

\begin{equation}
     \langle{\sigma_{y}^{i}}{\sigma_{y}^{j}}\rangle  = 
    \begin{cases}
        1, & \text{if } i=j\\
        \frac{1}{2^{N-1}}[1-\displaystyle\sum_{k=1}^{N-1}A^N_k\cos(k\varphi), & \text{if } i=1\text{ or }j=1 \\
        \frac{1}{4}(1-\cos2\varphi),  & \text{if } i\neq1\text{ and }j\neq1 \\
    \end{cases}
\end{equation}
where 
\begin{equation*}
A^N_k = 
    \begin{cases}
        1, & \text{if N=2}\\
        \binom{N-3}{k-2}-\binom{N-3}{k}, & \text{otherwise} \\
    \end{cases}
\end{equation*}
${}^{-1}C_0 = (-1)^0 = 1$ using generalized binomial, and
${}^nC_r=0$ for $r<0$ by convention.

The analytical plots (verified using numerical simulations)
for QFI of $N=2,4,6,8,10$ qubits as a function of weight
$\varphi$ are shown in FIG.~\ref{fig:star_plot}. The solid
and dashed curves correspond to $\sigma_x$  and $\sigma_y$
direction encoding respectively. Except for $N=2$,
$\sigma_x$ encoding yields substantially higher QFI over a
broad range of $\varphi$. However, $\sigma_y$ encoding
exceeds the separable state bound, $\mathcal{F}_S=N$, in
certain intervals where $\sigma_x$ encoding remains at or
below this bound. These results highlight the dependence of
metrological sensitivity on both the preparation weight and
the encoding direction.

\subsection{Complete Graph}
\label{subsec:metrology_complete}
\begin{figure}[h]
  \centering
    % The background image
    \begin{overpic}[width=\linewidth]{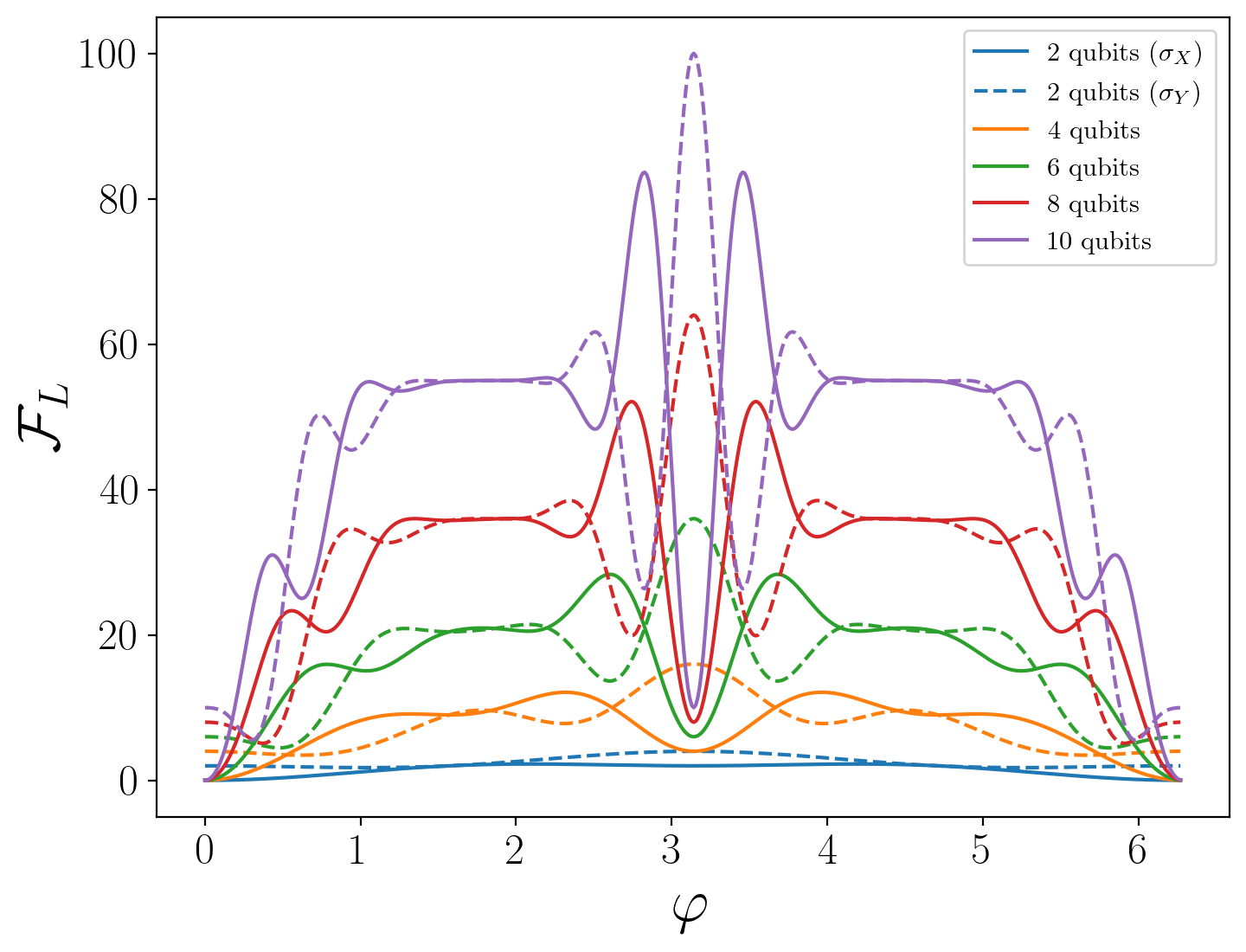}
        % The inset image placed at (x=60%, y=10%) with a width of 25% of the background
        \put(15,48){\includegraphics[scale=0.15]{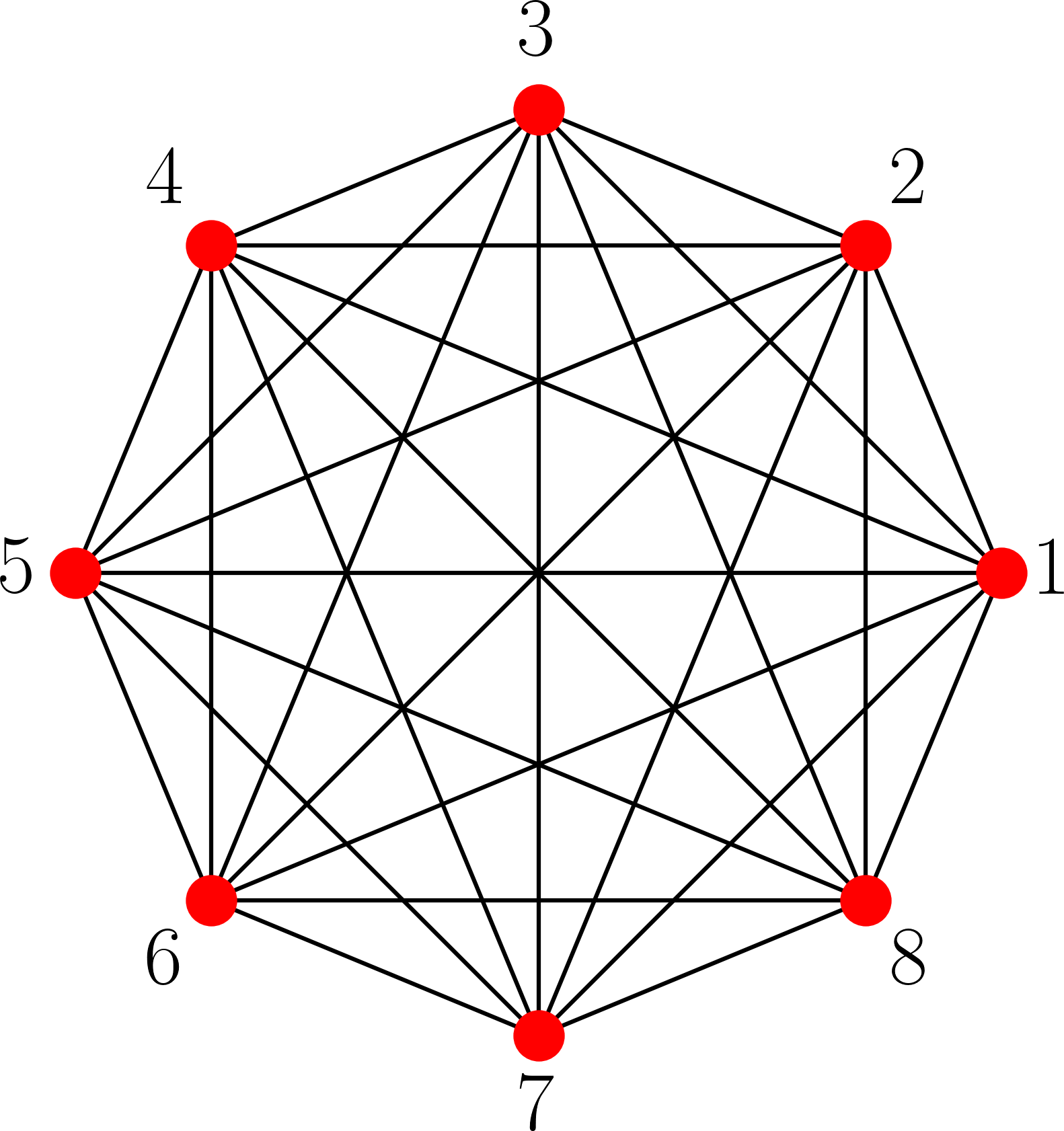}}
    \end{overpic}
    \caption{Quantum Fisher Information ($\mathcal{F}_{C}$)
as a function of $\varphi$ for Complete Graph. Solid lines
correspond to  $\sigma_x$ 
 encoding  and the
dashed lines  to the  $\sigma_y$
encoding.}
  \label{fig:complete_plot}
\end{figure}

Starting from all $N$-qubits in the product state
$|+\rangle^{\otimes N}$, the $N$-qubit complete graph is
prepared by applying {\it Controlled-phase} gates between
every pair of qubits ($q_iq_j$) with ($i<j$), as 
illustrated in FIG.~\ref{fig:complete_plot} for N=8. 
This defines a
complete graph topology where each qubit is coupled with
every other qubit. The general $N$-qubit complete weighted
graph can then be described as,

\begin{equation}
    |G_C\rangle = \prod_{\substack{i=1\\j=1\\i<j}}^N
U(\varphi_{ij})|+\rangle^{\otimes N}.
\end{equation}

As with the star graph, to evaluate QFI, we calculate one
and two-qubit expectation values for $\sigma_x$ and
$\sigma_y$. Since the complete graph has no distinction
among the qubits other than the weights between them, for
uniform edge weights, the contributions from all qubits are
the same. Therefore, the expectations are calculated between
one (two) representative qubits and multiplied by the number
of contributing pairs. The single-qubit expectations are
\begin{equation}
\langle{\sigma_{x}^{i}}\rangle = 
\frac{1}{2^{N-1}}\left[1+\sum_{k=1}^{N-1}\binom{N-1}{k}\cos(k\varphi)\right]
\end{equation}

\begin{equation}
\langle{\sigma_{y}^{i}}\rangle = 
\frac{1}{2^{N-1}}\sum_{k=1}^{N-1}\binom{N-1}{k}\sin(k\varphi)
\end{equation}

Excluding the case when the two indices correspond to the
same qubit ($i=j$), for which the contribution is 1 (for
both $\sigma_x$ and $\sigma_y$), the two-qubit expectation
values ($\langle{\sigma^i_\mu}{\sigma^j_\mu}\rangle$)
evaluate to

\begin{eqnarray}
\langle{\sigma_{x}^{i}}{\sigma_{x}^{j}}\rangle  &=& 
\frac{1}{2^{N-1}}\left[2^{N-2}+\sum_{k=0}^{N-2}
\tbinom{N-2}{k}\cos((2k+1)\varphi)\right] \nonumber \\
\langle{\sigma_{y}^{i}}{\sigma_{y}^{j}}\rangle  &=&
   \frac{1}{2^{N-1}}\left[2^{N-2}-\sum_{k=0}^{N-2} 
\tbinom{N-2}{k}\cos((2k+1)\varphi)\right]\nonumber \\
\end{eqnarray}

FIG.~\ref{fig:complete_plot} shows the analytical plots of
QFI ($\mathcal{F}_{C}$) for an $N$-qubit 
complete graph as a function of the control phase gate 
angle $\varphi$, with solid lines depicting the 
$\sigma_x$ encoding and dashed lines the $\sigma_y$
encoding. Both encodings show similar performance 
across majority of the $\varphi$ range, with the exception 
of a short region around $\varphi=\pi$. The encodings have 
almost completely opposite performance in this region 
around $\pi$ with $\sigma_x$ encoding resulting 
in a minimal $\mathcal{F}=N$ at $\varphi=\pi$ and showing 
good performance  as we move away 
from $\varphi=\pi$, while $\sigma_y$ encoding reaches 
the Heisenberg Limit ($=N^2$) at $\varphi=\pi$ 
and the performances 
diminishes quickly as we move away from $\varphi=\pi$. The
authors in~\cite{Shettell_2020} reach the same observation
for $\varphi=\pi$ by utilizing local Clifford operation.
Expressing QFI in terms of graph state stabilizers, we get
QFI = number of stabilizers of the form $\pm \sigma_x^i$ or
$\sigma_x^i\sigma_x^j$. And given two true-twin vertices $(i,j)$, the
associated graph is stabilized by Pauli operator 
$\sigma_y^i\sigma_y^j$.
The authors utilize these facts to maximize QFI by
increasing the number of stabilizers of
$\sigma_x^i\sigma_x^j$ form by
performing a local Clifford operation 
$L\sigma_yL^{\dagger}=\sigma_x$ on
the true twins.
The net effect of applying $L=S^{\dagger}=
\begin{pmatrix}
1 & 0 \\
0 & -i 
\end{pmatrix}
$ on all qubits (every qubit in a complete graph is a true
twin of every other qubit) followed by $\sigma_x$ encoding
is the $\sigma_y$ encoding, i.e. 
\begin{equation}
\ket{G_{C}(\theta)}=e^{-i\theta\sum\sigma_x} S^{\dag}
\ket{G_C} = e^{-i\theta\sum\sigma_y}\ket{G_C}
\end{equation}
Thus as we show above, instead of applying local
Clifford operation to the
state and then encoding in $\sigma_{x}$ direction, we can
directly encode in the $\sigma_{y}$ direction and achieve
the Heisenberg limit.
%%%%%%%%%%%%%%%%%%%%%%%%%%%%%%%%%%%
\subsection{Ladder Graph}
\label{subsec:metrology_ladder}
\begin{figure}[h]
 \centering
 % The background image
   \begin{overpic}[width=\linewidth]{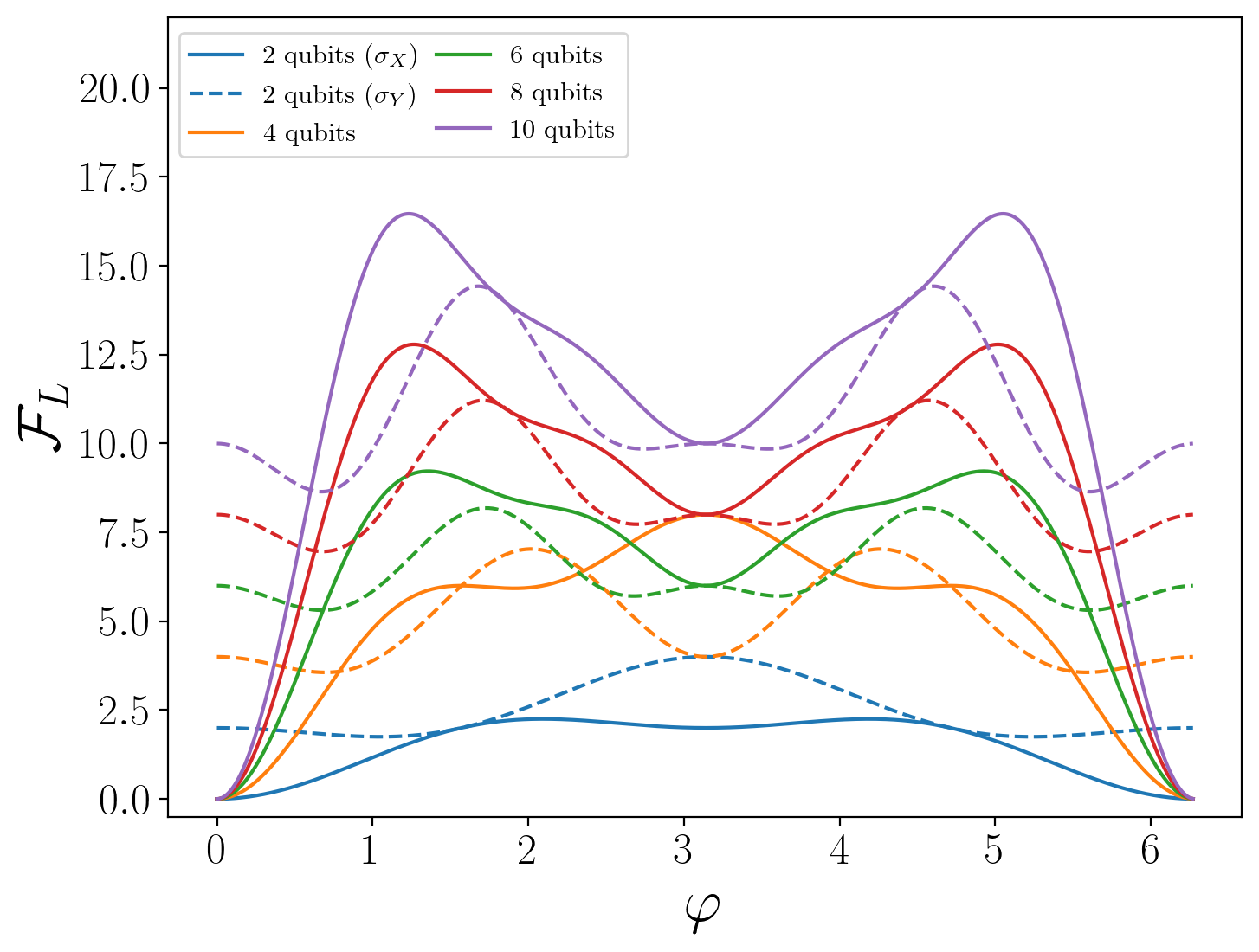}
	%\put(68,60){\includegraphics[scale=0.20]{structures/structure_ladder.png}}
    \put(52.5,56.75){\includegraphics[scale=0.49]{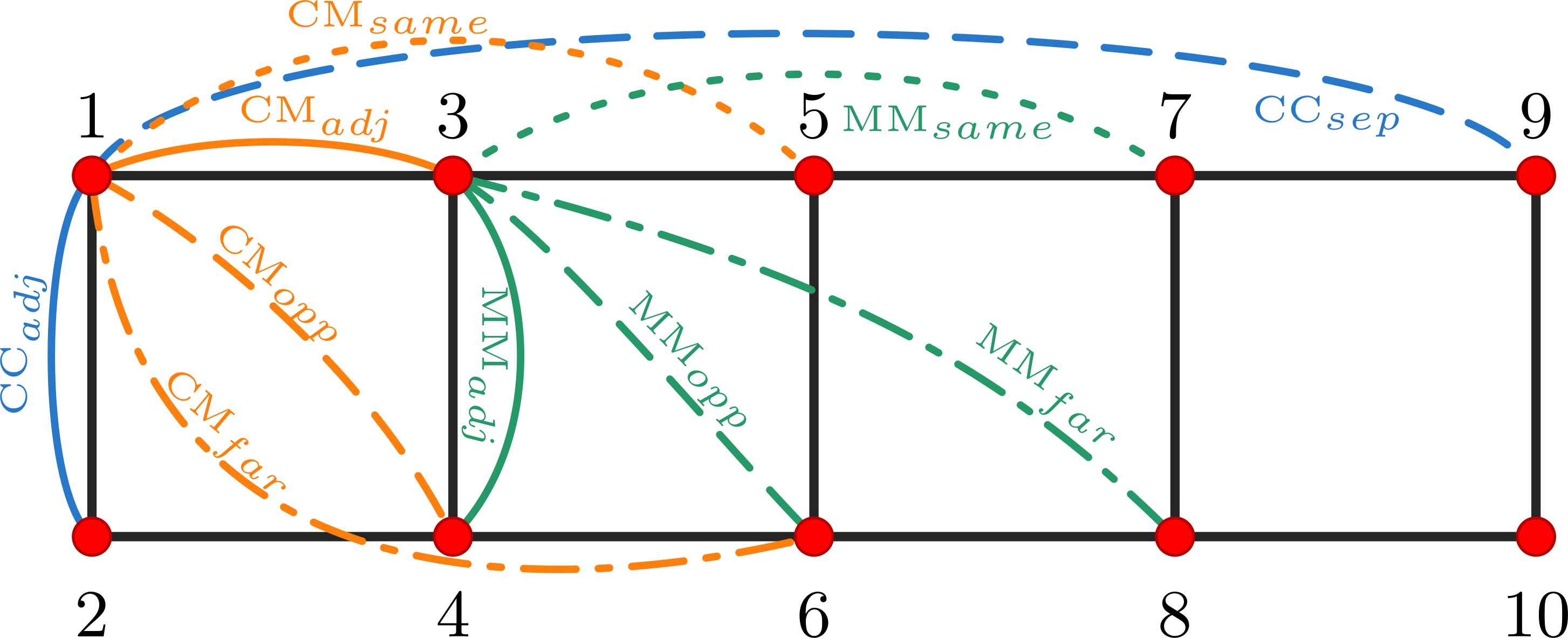}}
    \end{overpic}
  \caption{Quantum Fisher Information ($\mathcal{F}_{L}$) as
a function of $\varphi$ for the Ladder Graph. Solid lines
correspond to the $\sigma_x$ encoding and
dashed lines  to the  $\sigma_y$
encoding.}
  \label{fig:ladder_plot}
\end{figure}

Inspired by the connectivity patterns found in crystal
lattices and other regular structures studied in condensed
matter physics, this configuration arranges 
$N$ qubits in a ladder graph. The Ladder graph 
configuration with applied {\it Controlled-phase} unitaries 
between nearest neighbors is shown in the upper 
right corner of
FIG.~\ref{fig:ladder_plot}.

For the ladder graph, we define three sets of edges,
$E_{even}=\{(2k,2k+2):1\le k\le N/2-1\}$,
$E_{odd}=\{(2k+1,2k+3):0\le k\le N/2-2\}$,
$E_{rung}=\{(2k+1,2k+2):0\le k\le N/2-1\}$. Then the 
entire edge set becomes
$E_L = E_{even}\cup E_{odd}\cup 
E_{rung}$. The $N$-qubit ladder graph is created 
starting from the initial product state 
$\ket{+}^{\otimes N}$ and applying the 
{\it Controlled-phase}
gate to all the pairs of indices in $E_L$:

\begin{equation}
    \ket{G_L} = \prod_{(i,j)\in E_L} U(\varphi_{ij})\ket{+}^{\otimes N}
\end{equation}

For the ladder graph, the relevant expectation values are
determined by the position of the qubits within the ladder.
Unlike the star graph, the ladder has translational and
reflection symmetries that divide its vertices into two
inequivalent classes: the corner vertices (C) and the middle
vertices (M). Consequently, all single-qubit expectation
values fall into these two classes. The single-qubit
contribution to the QFI is therefore obtained by evaluating
one representative of each class and accounting for their
multiplicities.  The expressions for each
representative class evaluate to:

\noindent Middle node:
    \begin{eqnarray}
        \braket{\sigma_x} &=&
	\frac{e^{3 i \varphi}}{16} + \frac{3 e^{2 i
\varphi}}{16} + \frac{3 e^{i \varphi}}{16} + \frac{1}{8} +
\frac{3 e^{- i \varphi}}{16} \nonumber \\ &&+ \frac{3 e^{- 2 i
\varphi}}{16} + \frac{e^{- 3 i \varphi}}{16} \nonumber \\
        \braket{\sigma_y} &=&
	- \frac{i e^{3 i \varphi}}{16} - \frac{3 i e^{2 i
	  \varphi}}{16} - \frac{3 i e^{i \varphi}}{16} +
\frac{3 i e^{- i \varphi}}{16} \nonumber \\ &&+ \frac{3 i e^{- 2 i
\varphi}}{16} + \frac{i e^{- 3 i \varphi}}{16}
    \end{eqnarray}

\noindent Corner Node:
    \begin{eqnarray}
        \braket{\sigma_x} &=&
	\frac{e^{2 i \varphi}}{8} + \frac{e^{i \varphi}}{4}
+ \frac{1}{4} + \frac{e^{- i \varphi}}{4} + \frac{e^{- 2 i
\varphi}}{8}\nonumber \\
        \braket{\sigma_y} &=&
	- \frac{i e^{2 i \varphi}}{8} - \frac{i e^{i
	  \varphi}}{4} + \frac{i e^{- i \varphi}}{4} +
\frac{i e^{- 2 i \varphi}}{8}
    \end{eqnarray}

For the two-qubit terms, the relevant classification is more
involved because the correlators depend not only on the
vertex types but also on the relative positions of the two
vertices. The symmetries of the ladder reduce all possible
pairs to a finite set of geometrically distinct
configurations, as depicted by the curved lines 
in the ladder graph in FIG.~\ref{fig:ladder_plot}. 
We classify these according to whether the
two vertices are corner–corner, corner–middle, or
middle–middle pairs, and then further according to their
separation along the ladder and their relative positions on
the two horizontal rows.
\begin{itemize}
 \item {\bf Corner–Corner pairs (\textbf{CC}):} For the CC pairs there are
 two generic configurations. The first, ($CC_{adj}$), corresponds 
 to corners connected by an edge, while ($CC_{sep}$) describes
 separated corner vertices. The latter contains two
 finite-size exceptions: for (N=4) and (N=6), the geometry
 produces configurations that are not equivalent to the
 generic separated-corner case. We denote these by
 ($CC_{sep4}$) and ($CC_{sep6}$), respectively.
 \item {\bf Corner–Middle pairs (\textbf{CM}):} The CM 
 geometry gives four
 distinct generic configurations. The ($CM_{adj}$) class
 contains adjacent corner and middle vertices. When one
 vertex lies between the two selected vertices, their
 relative position with respect to the two horizontal rows
 matters: ($CM_{opp}$) denotes vertices on opposite rows,
 whereas ($CM_{same}$) denotes vertices on the same row. Once
 the separation exceeds one intermediate vertex, this
 distinction is no longer relevant, giving the ($CM_{far}$)
 class.
 \item {\bf Middle-Middle pairs (\textbf{MM}):} The MM
 vertices give four configurations. Adjacent middle vertices 
 form the ($MM_{adj}$) class. For pairs with one intermediate
 vertex,
 ($MM_{opp}$) and ($MM_{same}$) distinguish opposite-row and
 same-row configurations, respectively. All pairs with two 
 or more intermediate vertices belong to the ($MM_{far}$) 
 class.
\end{itemize}

Thus, apart from the two finite-size exceptions, the
two-qubit expectation values reduce to ten 
unique configurations, as shown in the upper right corner of 
FIG.~\ref{fig:ladder_plot}:
\begin{eqnarray*}
&&
[CC_{adj},\,\, CC_{sep},\,\,
CM_{adj},\,\, CM_{opp},\,\, CM_{same},\\
&&CM_{far},\,\,
MM_{adj},\,\, MM_{opp},\,\, MM_{same},\,\, MM_{far}
].
\end{eqnarray*}
The two-qubit contributions are then obtained by multiplying
the expectation value associated with each configuration by
the number of unordered qubit pairs belonging to that
configuration. The number of possible pairings and
expectation values for each class are detailed in
Appendix~\ref{app:analytical_ladder}.

In FIG.~\ref{fig:ladder_plot} we plot QFI $
(\mathcal{F}_L)$ as
a function of $\varphi$ for the 2D Ladder Graph for
$N=2,4,6,8,10$, with solid lines corresponding to using
$\sigma_x$ as the encoding unitary and dashed lines for
$\sigma_y$. The overall performance is 
lower compared
to star and complete graph's schemes, but surpases 
SQL for a broader range of weights.  Both
encodings show similar performance, and with the exceptions
of $N=2$ and a small $\varphi$ range for $N=4$, $\sigma_y$
offers no advantage over $\sigma_x$ for the 2D ladder graph,
in terms of both the magnitude above SQL and the range of
$\varphi$.

In this section,
we  investigated different classes of graph state
that theoretically enable significant quantum
advantages in metrology and where  QFI
 surpasses SQL and even reach the Heisenberg Limit for the
case of complete graph. Practical and experimental
implementations often do not fully take advantage of these
benefits due to imperfect state preparation and imperfect
encoding. We study these scenarios in detail in the next
Section~\ref{sec:imperfections}, where we explore how the
three prototypical graph families (star, complete, and
ladder) behave under implementation errors and practical
imperfections.
%%%%%%%%%%%%%%%%%%%%%%%%%%%%%%%%%%%%%%%%%%%%%%%
\section{Imperfections and  Errors in implementation}
\label{sec:imperfections}
In an ideal setting, a perfectly prepared graph state with a
global encoding unitary ($\sigma_x$ or $\sigma_y$ applied to
every qubit) can achieve a Fisher information
($\mathcal{F}$) that scales quadratically with the number of
probe qubits, i.e. can reach Heisenberg‑limited
precision.  In practice
however, several kinds of errors threaten this advantage.
In this section, we focus on two such imperfections 
namely the structural errors and operational errors.
Structural errors occur when the states are prepared with 
non-ideal $\varphi$ values which also include states with 
missing/deleted edges ($\varphi=0$). The 
operational errors correspond to scenarios where only a
subset of the qubits end up getting exposed to the encoding
interaction.
%%%%%%%%%%%%%%%%%%%%%%%%%%%%%%%%%%%%%%%%%%%%%%%
\subsection{Random Weighted Graph}
\label{random_weights}

We have used various graph states for estimation in the
previous section. We begin by asking how resilient is the 
performance of these states in metrology to changes in 
the values of $\varphi$. 
While the  plots of $\mathcal{F}$ vs $\varphi$
given in
FIGs.~\ref{fig:star_plot},\ref{fig:complete_plot} \&
\ref{fig:ladder_plot} tell us 
how performance varies
with $\varphi$,  we now  focus on the windows of $\varphi$
values where performance is high.
We setup an optimization around the
$\varphi_{optimal}$, defined as $\varphi$ for which 
$\mathcal{F}$ is maximum given $\varphi_i=\varphi$ 
$\forall i$,
to find a range $\varphi \in$ ($\varphi_{min},\varphi_{max}$) 
such that  for $\varphi$ 
within this range, the resulting graph
state's $\mathcal{F}$ loss is within 10\% of its maximum
value. The resulting $\varphi$ ranges are as listed in
Table~\ref{table:10_percent_phi_ranges}.

\begin{table}[h]
    \begin{ruledtabular}
        \begin{tabular}{lccr}
	   \bf{Config} & \bf{$\mathcal{F}_{max}$} &
\bf{$\varphi$ range} & \bf{\% of 2$\pi$} \\\hline \T
	    Star($\sigma_x$) & 26 & (2.62, 3.66) & 16.60 \\
	    Star($\sigma_y$) & 9.39 & (0.89, 1.85) $\cup$
(4.44,5.39) & 30.45 \\
	    Complete($\sigma_x$) & 28.25 & (2.43, 2.74)
$\cup$ (3.54, 3.86) & 10.08 \\
            Complete($\sigma_y$) & 36 & (3.01, 3.27) & 4.23 \\
            Ladder($\sigma_x$) & 9.22 & (1.12, 1.90) $\cup$ (4.39, 5.16) & 24.57 \\
            Ladder($\sigma_y$) & 8.18 & (1.10, 2.06) $\cup$ (4.23, 5.18) & 30.36 \\
        \end{tabular}
    \end{ruledtabular}
\caption{The $\varphi$ ranges for which
$\mathcal{F}(\varphi_i)$ with all
$\varphi_i\in\{\varphi\text{ range}\}$ are within 10\%
 of $\mathcal{F}_{max}$.
Rows correspond to a  6-qubit Star,
Complete, and Ladder graphs for $\sigma_x$ and $\sigma_y$
encodings . Last column denotes the percentage of the
full [0,2$\pi$] range that the optimized range covers.}
\label{table:10_percent_phi_ranges} 
\end{table}

Even though the complete graph ($\sigma_y$) offers the
highest $\mathcal{F}_{max}$, its stability to $\varphi$
variations is quite low: a 10\% drop in
$\mathcal{F}(\varphi_i)$ is seen in just the 4.23\% of the
$\varphi$ range around $\varphi_{optimal}=\pi$. The star
graph ($\sigma_x$) achieves the next highest
$\mathcal{F}_{max}$ with considerably higher tolerance
(about 4 times) to $\varphi$ variations. A general trend is
seen with higher the achieved $\mathcal{F}_{max}$, lower the
$\varphi$ tolerance range.

We also explore how far can these limits be stretched while
still retaining some benefit beyond the SQL.
Table~\ref{table:phi_ranges} lists the optimized $\varphi$
ranges for which $\mathcal{F}(\varphi_i)>SQL$ holds true
empirically (for a random sample of 100,000).

\begin{table}[h]
    \begin{ruledtabular}
        \begin{tabular}{lcr}
            \bf{Config} & \bf{$\varphi$ range} & \bf{\% of 2$\pi$} \\\hline \T
            Star($\sigma_x$) & (1.35, 4.93) & 57.06 \\
            Star($\sigma_y$) & (0.30, 2.59) $\cup$ (3.69, 5.98) & 72.80 \\
            Complete($\sigma_x$) & (0.89, 3.27) $\cup$ (3.02, 5.40) & 71.84 \\
            Complete($\sigma_y$) & (1.54, 4.74) & 51.05 \\
            Ladder($\sigma_x$) & (1.05, 3.14) $\cup$ (3.14, 5.24) & 66.67 \\
            Ladder($\sigma_y$) & (1.15, 1.97) $\cup$ (4.32, 5.14) & 26.18 \\
        \end{tabular}
    \end{ruledtabular}
    \caption{$\varphi$ ranges for which 100,000 random samples of $\mathcal{F}(\varphi_i)$ with all $\varphi_i\in\{\varphi\text{ range}\}$ are above the SQL for 6-qubit Star, Complete, and Ladder graphs for $\sigma_x$ and $\sigma_y$ encoding unitary.}
\label{table:phi_ranges}
\end{table}

\begin{figure}[h]
    \centering
    \includegraphics[width=\linewidth]{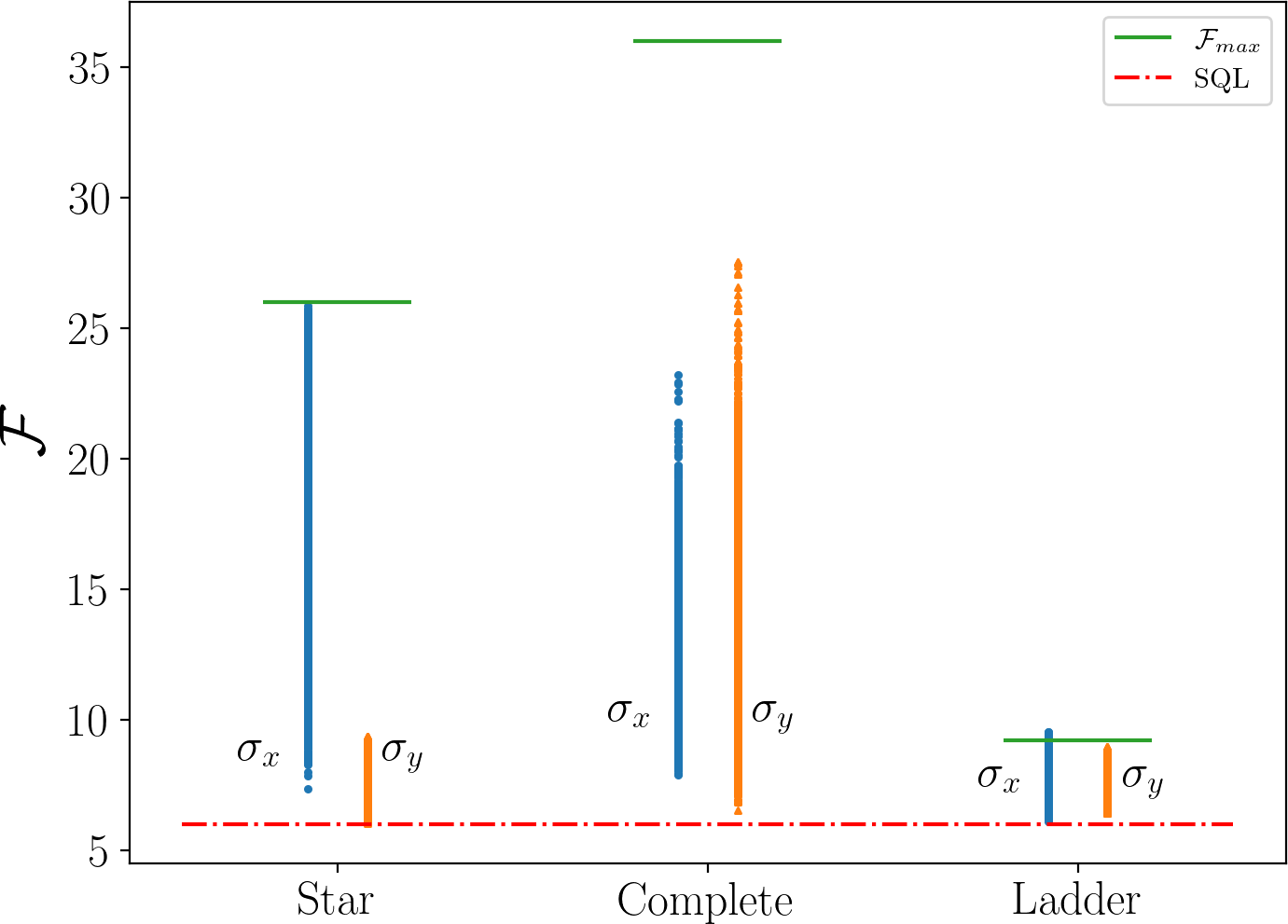}
    \caption{$\mathcal{F}(\varphi_i)$ distribution for the 6
qubit Star, Complete, and Ladder configurations when
$\varphi_i$ are sampled from their respective optimized
range from TABLE~\ref{table:phi_ranges}. Blue dots denote
the $\sigma_x$ encoding, and orange triangles $\sigma_y$.
Dot-dashed red line is the SQL ($N=6$). Green lines mark the
$\mathcal{F}_{max}$ each configuration attains (irrespective
of encoding), with complete graph's marker reaching the
Heisenberg-Limit ($N^2=36$).}
    \label{fig:phi_range}
\end{figure}

FIG.~\ref{fig:phi_range} shows the $\mathcal{F}(\varphi_i)$
distribution of the 100,000 random samples for the 6 qubit star, complete, and ladder graphs. 
Looking at the $\mathcal{F}(\varphi_i)$'s spread across the
optimized ranges, we see star graph ($\sigma_x$) being the
most resilient to imperfections in 
$\varphi$. The lower tolerance of complete ($\sigma_y$) to 
variations in $\varphi$ is seen through the
$\mathcal{F}(\varphi_i)$ values over its optimized range,
which shows quite a similar distribution to that of the star
graph ($\sigma_x$) even though it achieves
$\mathcal{F}_{max}=36$ at $\varphi=\pi$.
Interestingly, the ladder graph ($\sigma_x$) at times
outperforms its $\mathcal{F}_{max}$ if one allows random
selection of different $\varphi_i$ from the optimized range.

\subsection{Edge Removal}
\label{edge_removal}

In this section, we investigate the impact of edge loss on
Fisher Information, where edge loss can be defined as
$\varphi_{edge}\rightarrow0$. We look at the average effect
of 100 random instances of k edge removals, i.e. average of
a 100 runs of $\mathcal{F}(\varphi_{optimal})$ when
k($=1,2,3$) edges are removed.
We also  calculate 
$\mathcal{F}(\varphi_{optimal})$ as a function of $\varphi$
via analytical calculations and simulations to make
comparisons.

\subsubsection{Star Graph}
\label{edge_removal_star}

\begin{figure}[t]
  \centering
  \includegraphics[width=\linewidth]{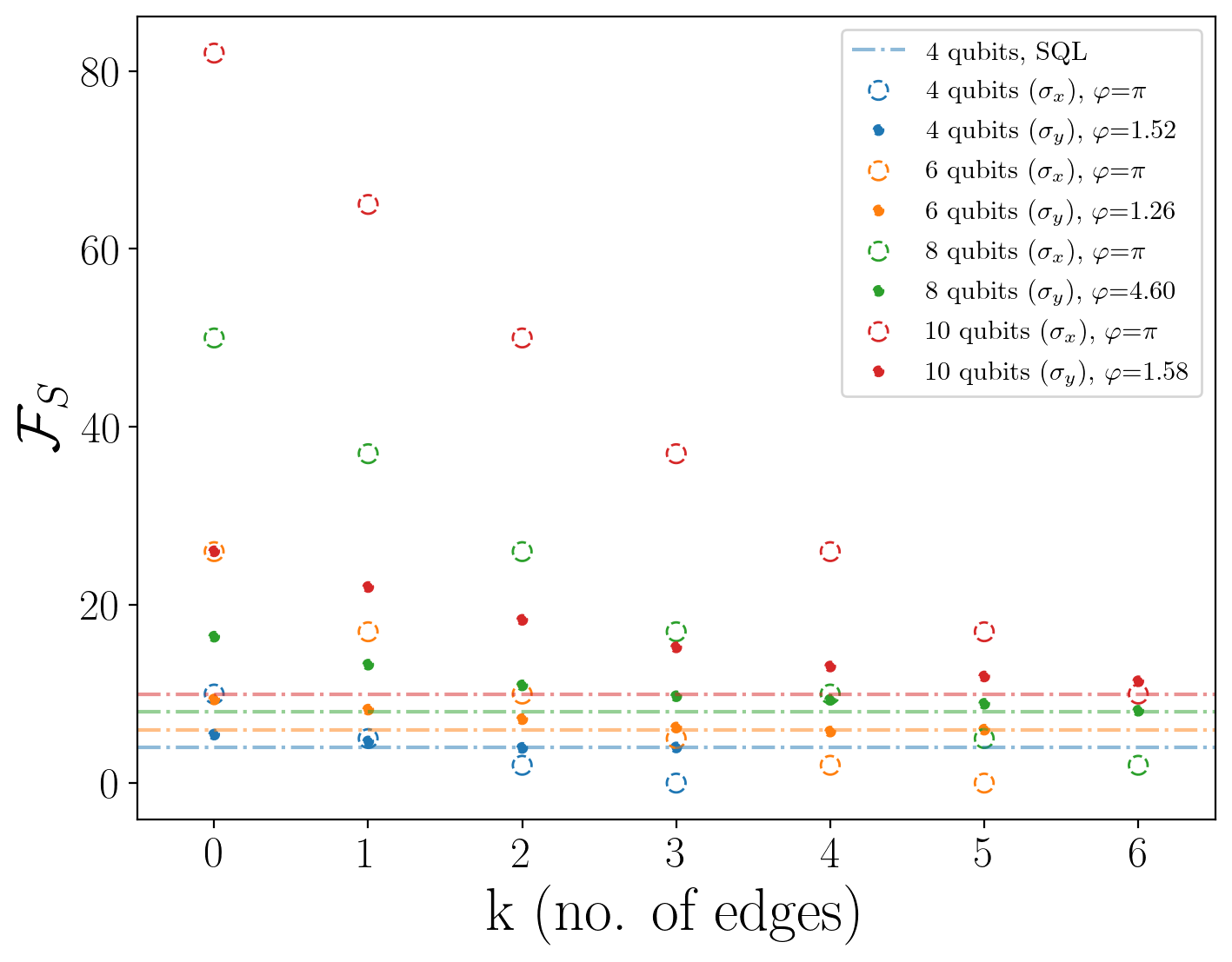}
  \caption{$\mathcal{F}$ for a star graph at
$\varphi=\varphi_{max}$ versus edges lost (k), averaged over
100 instances, each with k random edges removed. Dot-dashed
lines represent the SQL. Circle markers denote different
encoding strategies: hollow circles ($\sigma_x$) and solid
circles ($\sigma_y$).} \label{fig:star_edge_removal}
\end{figure}
%%%%%%%%%%%%%%%%%%%%%%%%%%%%%%%%%%%%%%%%
\begin{figure}[t]
\centering
\includegraphics[width=\linewidth]{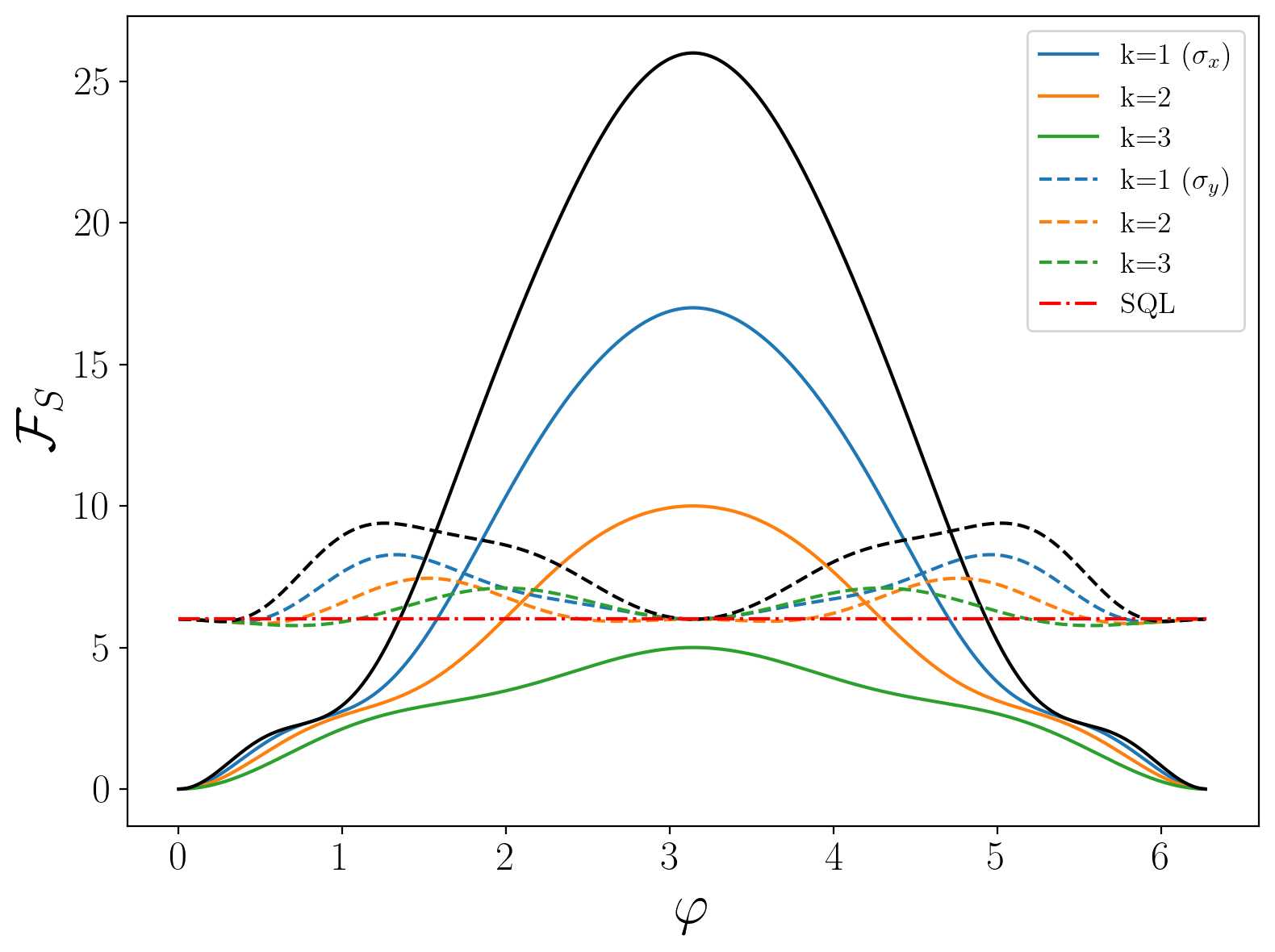}
\caption{The  QFI  $\mathcal{F}$
as a function of $\varphi$  as we
remove $k$ edges, for a 6-qubit star graph. The black curves
corresponds to $\mathcal{F}$ with all edges intact. Blue
marks correspond to single edge loss, orange for two, and
green for three. Solid lines represent $\sigma_x$ encoding,
and dashed lines $\sigma_y$.}
\label{fig:star_edge_trajectory}
\end{figure}
For a star graph, removing a single edge is equivalent to
reducing the number of qubits in the state as each qubit has
only a single edge with the central qubit. Therefore,
$\mathcal{F}(N,\varphi)$'s value for $k$ edge losses is
straightforward  and is the function
$\mathcal{F}(N-k,\varphi)$. We have also run
simulations to this effect and 
the plots  are shown in
FIG.~\ref{fig:star_edge_removal} and
FIG.\ref{fig:star_edge_trajectory}.

FIG.~\ref{fig:star_edge_removal} shows the QFI at the 
selected preparation phase
$\mathcal{F}(\varphi_{optimal})$ as a function of the number of 
missing edges, $k$. For the cases shown, the QFI under $\sigma_y$ 
encoding decreases with edge loss but remains at or above the 
separable benchmark, $\mathcal{F}=N$. In a star graph, each
missing edge leaves one peripheral qubit in $\ket{+}$, 
uncoupled from the remaining graph. Since all qubits 
subsequently undergo parameter encoding, each isolated qubit
contributes one unit of QFI under $\sigma_y$ encoding and 
zero under $\sigma_x$ encoding. When all preparation edges 
are absent, the probe reduces to $\ket{+}^{\otimes N}$, 
for which $\mathcal{F}_y=N$ and $\mathcal{F}_x=0$. This 
accounts for the different limiting behaviour of the two 
encoding directions. The observed inequality 
$\mathcal{F}_y\ge N$ at intermediate edge losses applies 
to the preparation phase and configurations considered here; 
it is not a general consequence of {\it Controlled-phase} 
preparation.

FIG.~\ref{fig:star_edge_trajectory} shows the possible
values that $\mathcal{F}(\varphi)$ can take as we remove
k($=1,2,3$) edges as a  function of $\varphi$. A
single trajectory is observed for each
k since each removal can only result in a unique $N-k$ star
graph configuration.

%%%%%%%%%%%%%%%%%%%%%%%%%%%%%%%%%%%%%%%%
\subsubsection{Complete Graph}
\begin{figure}[t]
\centering
\includegraphics[width=\linewidth]{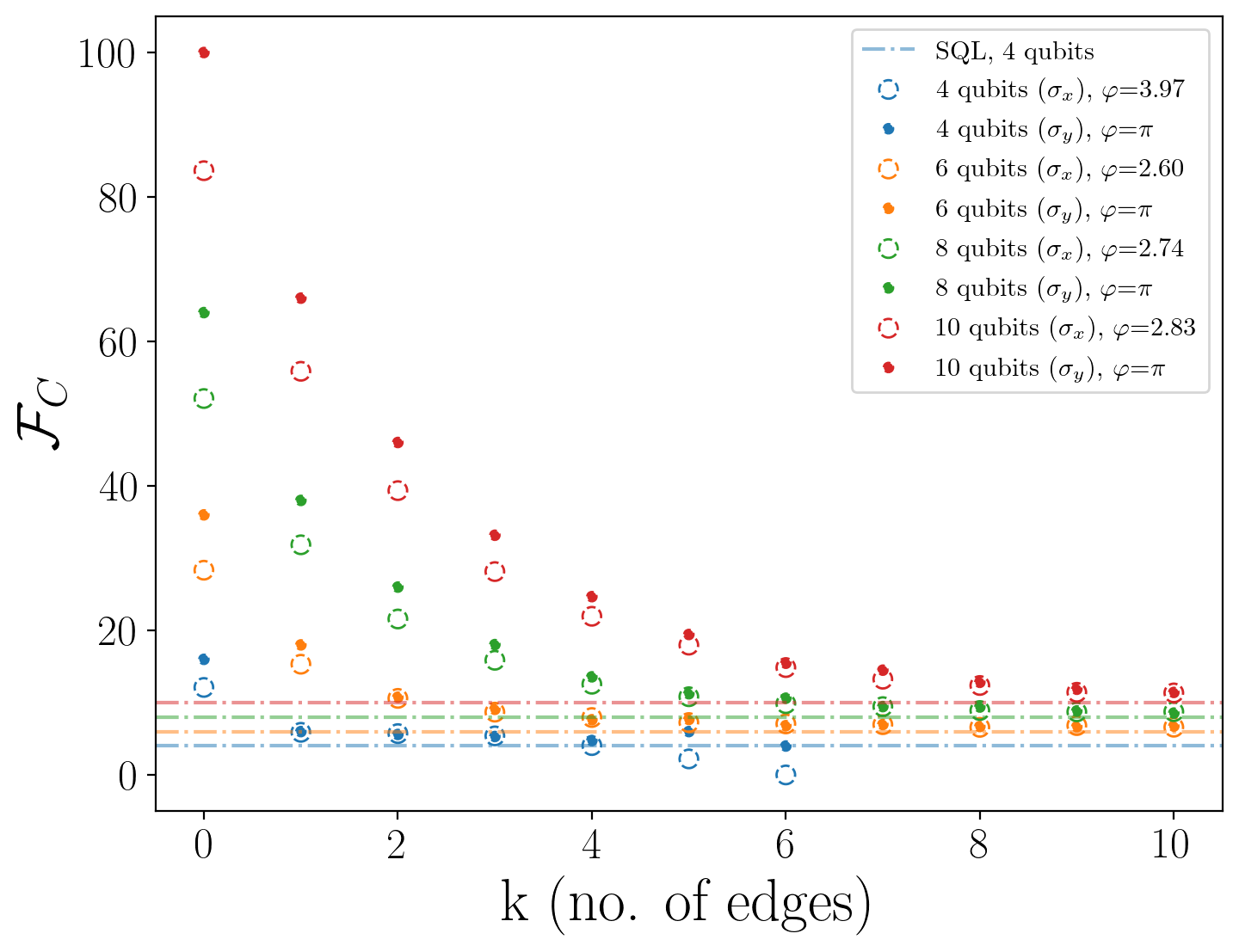}
\caption{$\mathcal{F}$ for a complete graph at
$\varphi=\varphi_{max}$ versus edges lost (k), averaged over
100 instances, each with k random edges removed. Dot-dashed
lines represent the SQL. Circle markers denote different
encoding: hollow circles ($\sigma_x$) and solid circles
($\sigma_y$).}
\label{fig:complete_edge_removal}
\end{figure}

%%%%%%%%%%%%%%%%%%%%%%%%%%%%%%%%%%%%%%%%
\label{edge_removal_complete}
Similar to the star graph, complete graphs
shows a decreasing $\mathcal{F}(\varphi_{optimal})$ with $k$
edges removed, as shown
in~FIG.~\ref{fig:complete_edge_removal}. Although 
the decay in this case is faster than that
for the star graph showing worse 
tolerance to edge loss errors. And
similarly, the $\sigma_y$ performance never dips below the
SQL irrespective of $k$. 
%%%%%%%%%%%%%%%%%%%%%%%%%%%%%%%%%%%%%%%
%%%%%%%%%%%%%%%%%%%%%%%%%%%%%%%%%%%%%%%
\begin{figure}[t]
\centering
\subfloat[$\sigma_x$ encoding]{%
\includegraphics[width=\linewidth]{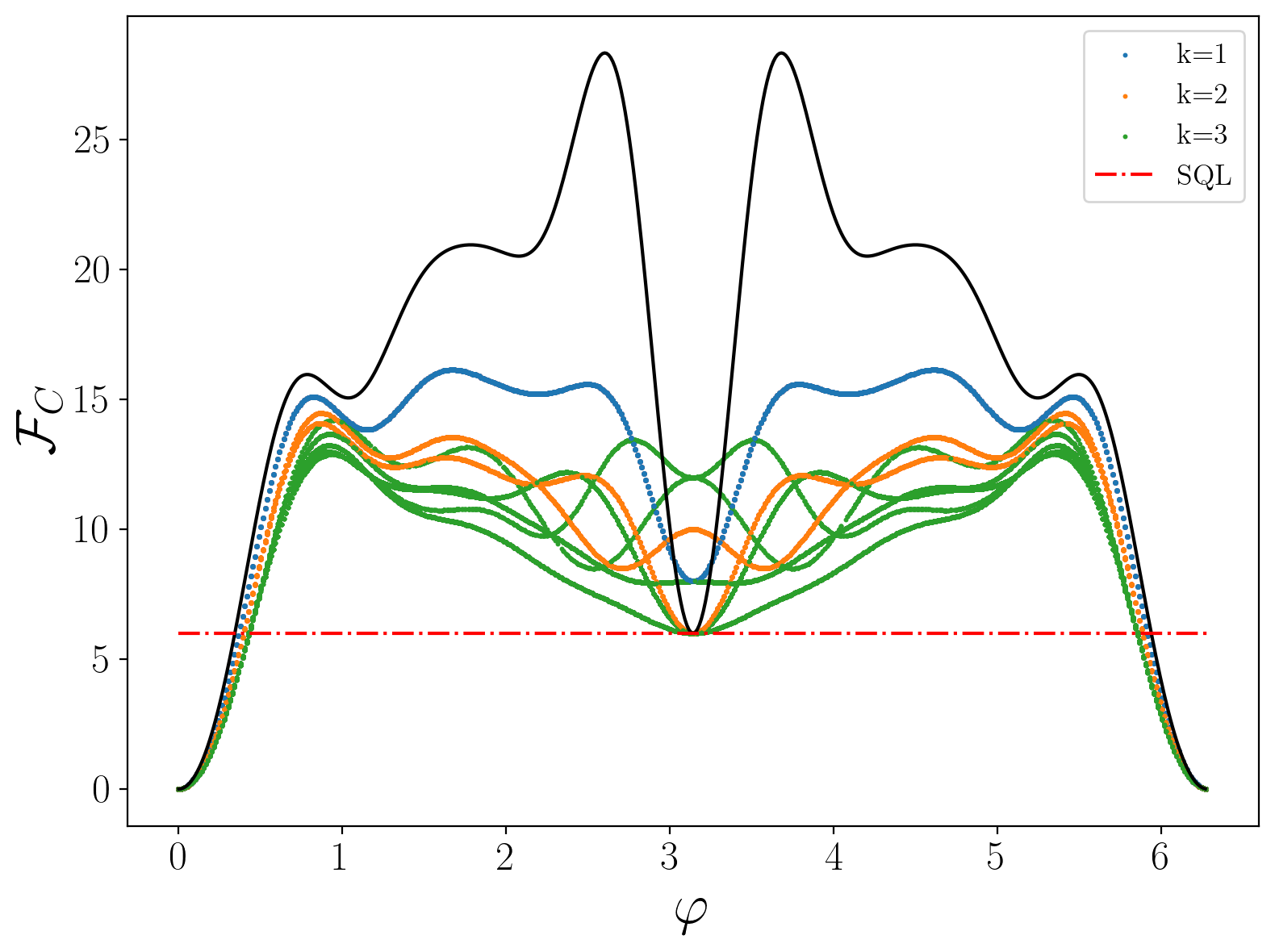}
\label{fig:complete_edge_trajectory_x}
}%

\subfloat[$\sigma_y$ encoding]{%
\includegraphics[width=\linewidth]{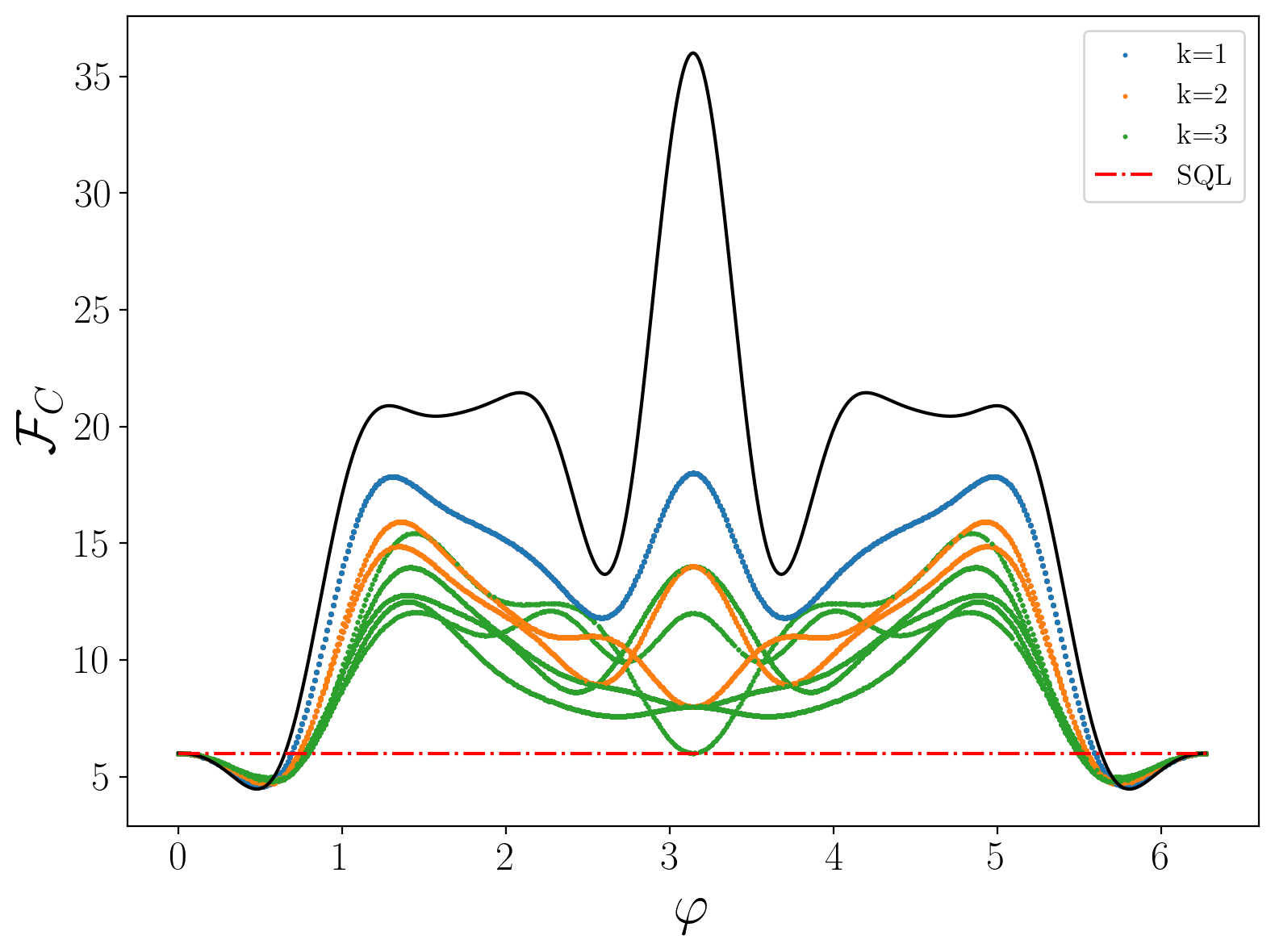}
\label{fig:complete_edge_trajectory_y}
}%
%%%%%%%%%%%%%%%%%%%%%%%%%%%%%%%%%%%%%%%
\caption{The possible $\mathcal{F}$ values as we remove
$k$ edges, for a 6-qubit complete graph. The black curve
corresponds to $\mathcal{F}$ with all edges intact. Blue
marks correspond to single edge loss, orange for two, and
green for three.}
\label{fig:complete_edge_trajectory}
\end{figure}
%%%%%%%%%%%%%%%%%%%%%%%%%%%%%%%%%%%%%%

The possible $\mathcal{F}(\varphi)$ values for a complete
graph shown in~FIG.~\ref{fig:complete_edge_trajectory}, 
depend upon the number of edges lost. 
For $k=1$ we see a unique decrease owing to 
each qubit's neighborhood being identical,
i.e. the contribution of each edge to $\mathcal{F}$ is
identical, and therefore the effect of removing a single
edge always results in the same $\mathcal{F}(\varphi)$.
However for $k\ge2$ we start seeing multiple values, based
on the qubit distinguishability resulting from initial edge
loses, and this trend continues with more distinguishability
added with each $k$. The $\sigma_y$ encoding shows a net
decrease in $\mathcal{F}$ with k for all $\varphi$ values.
However the $\sigma_x$ encoding around $\varphi=\pi$ shows a
possible increase in $\mathcal{F}$ with edge loss.
This stems from the QFI's dependence on $\varphi$ through
the cosine function and the resulting equivalence classes
from the removed edge's effect. The cosine dependence
results in a near 0 value of the correlations ($i\neq j$)
for $\varphi$ around $\pi$, with exact 0 at $\pi$. 
Crutially, the two-qubit correlation between
the vertices connected by the removed edge deviates from 
this trend. At $\varphi=\pi$ it not only survives, but 
increases the net QFI. The fisher information obtained in 
this case surpasses the classical shot noise limit (SQL). 
This result proves to be important because it marks the 
quantum mechanical advantage which enhances the metrological
sensitivity.
Additional edge losses can either create more vertices 
belonging to the improvement equivalence class resulting in
higher QFI, or cancels out the first edge-removal's effect,
bringing the QFI value back down. 

%%%%%%%%%%%%%%%%%%%%%%%%%%%%%%%%%%%%%%%
\subsubsection{Ladder Graph}
\label{edge_removal_ladder}
\begin{figure}[t]
\centering
\includegraphics[width=\linewidth]{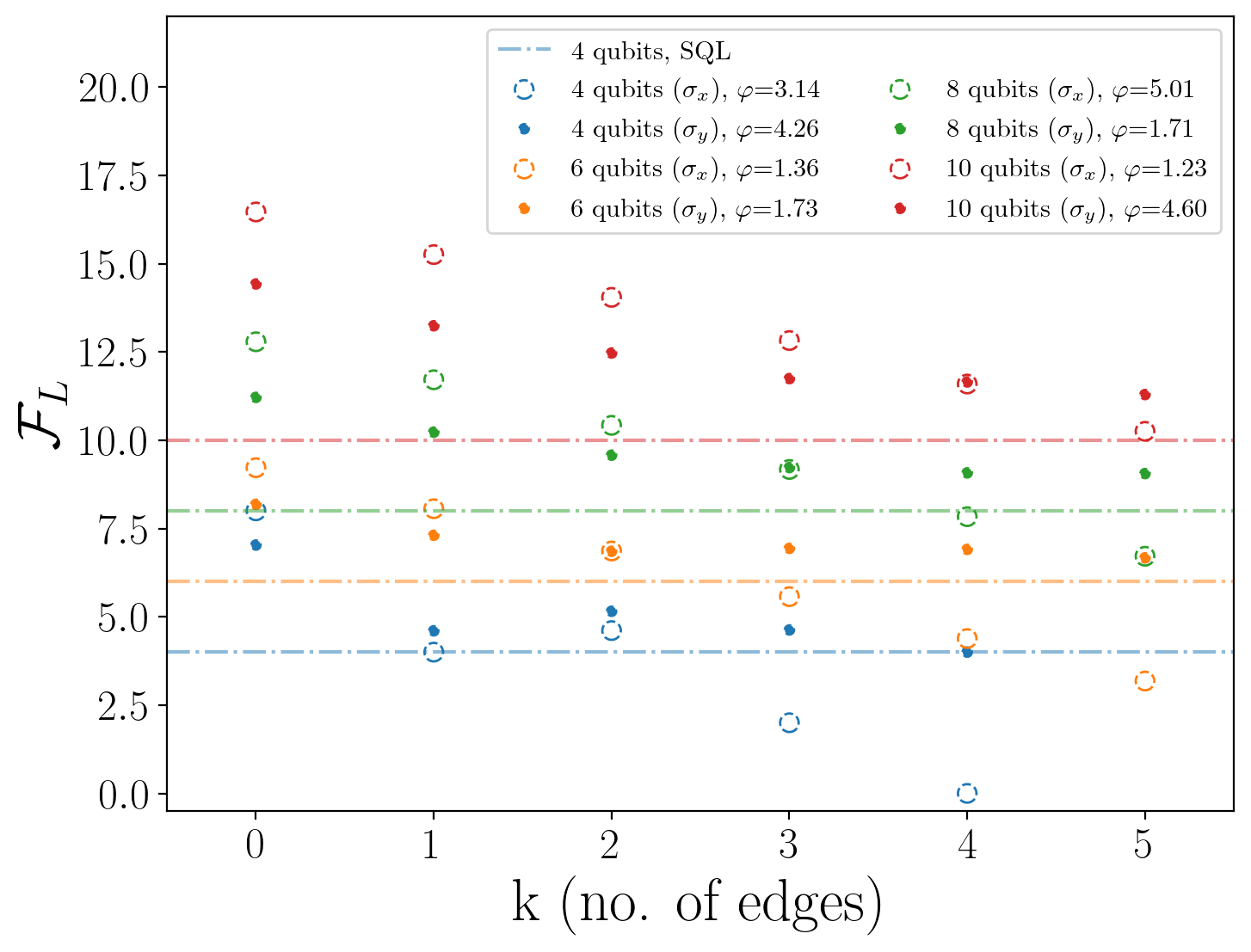}
\caption{$\mathcal{F}$ for a ladder graph at
$\varphi=\varphi_{max}$ versus edges lost (k), averaged over
100 instances, each with k random edges removed. Dot-dashed
lines represent the SQL. Circle markers denote encoding
strategies: hollow circles ($\sigma_x$) and solid circles
($\sigma_y$).}
\label{fig:ladder_edge_removal}
\end{figure}

\begin{figure}[t]
\centering
\subfloat[$\sigma_x$ encoding]{
\includegraphics[width=\linewidth]{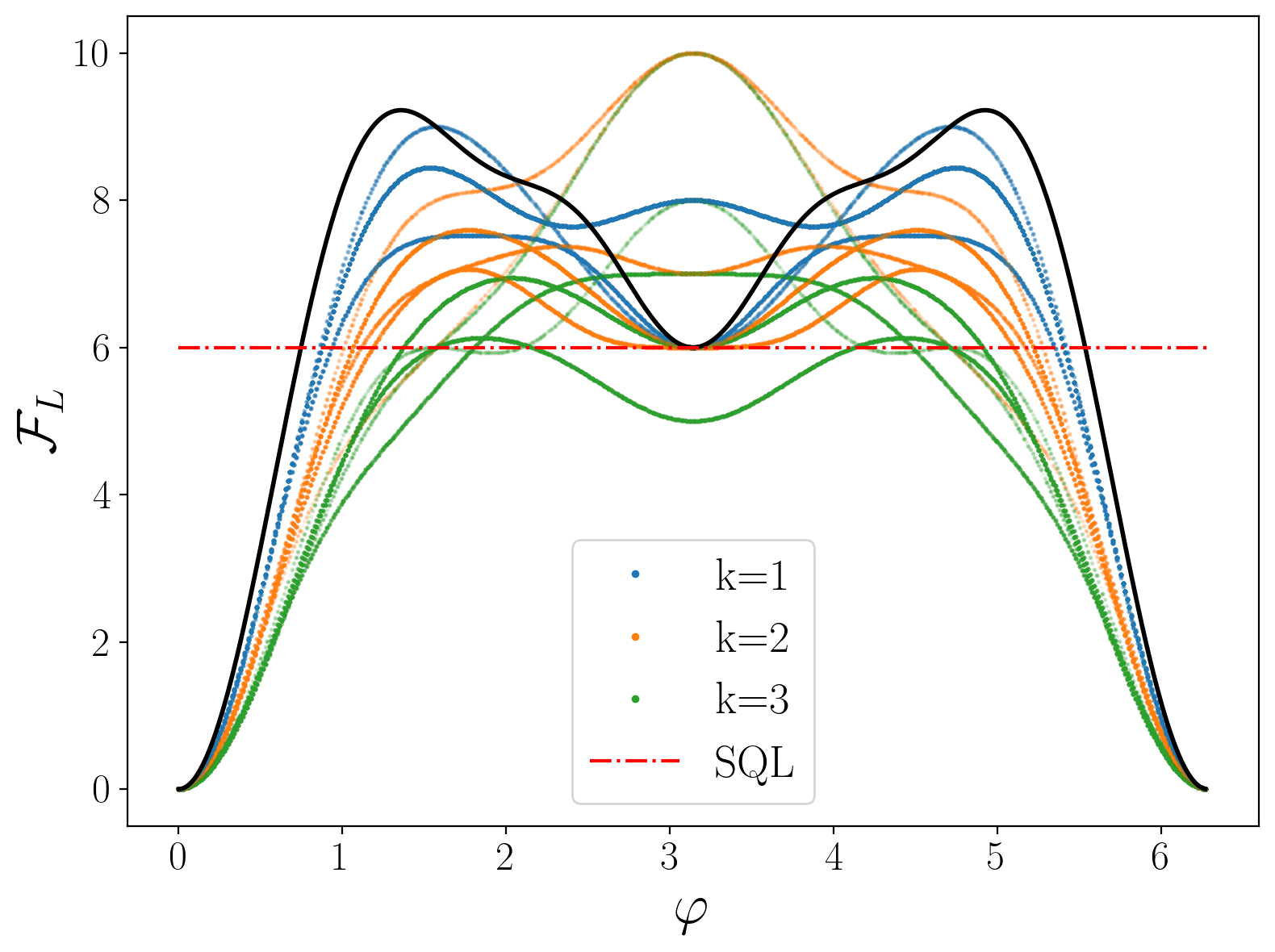}
\label{fig:ladder_edge_trajectory_x}
 }

\subfloat[$\sigma_y$ encoding]{
\includegraphics[width=\linewidth]{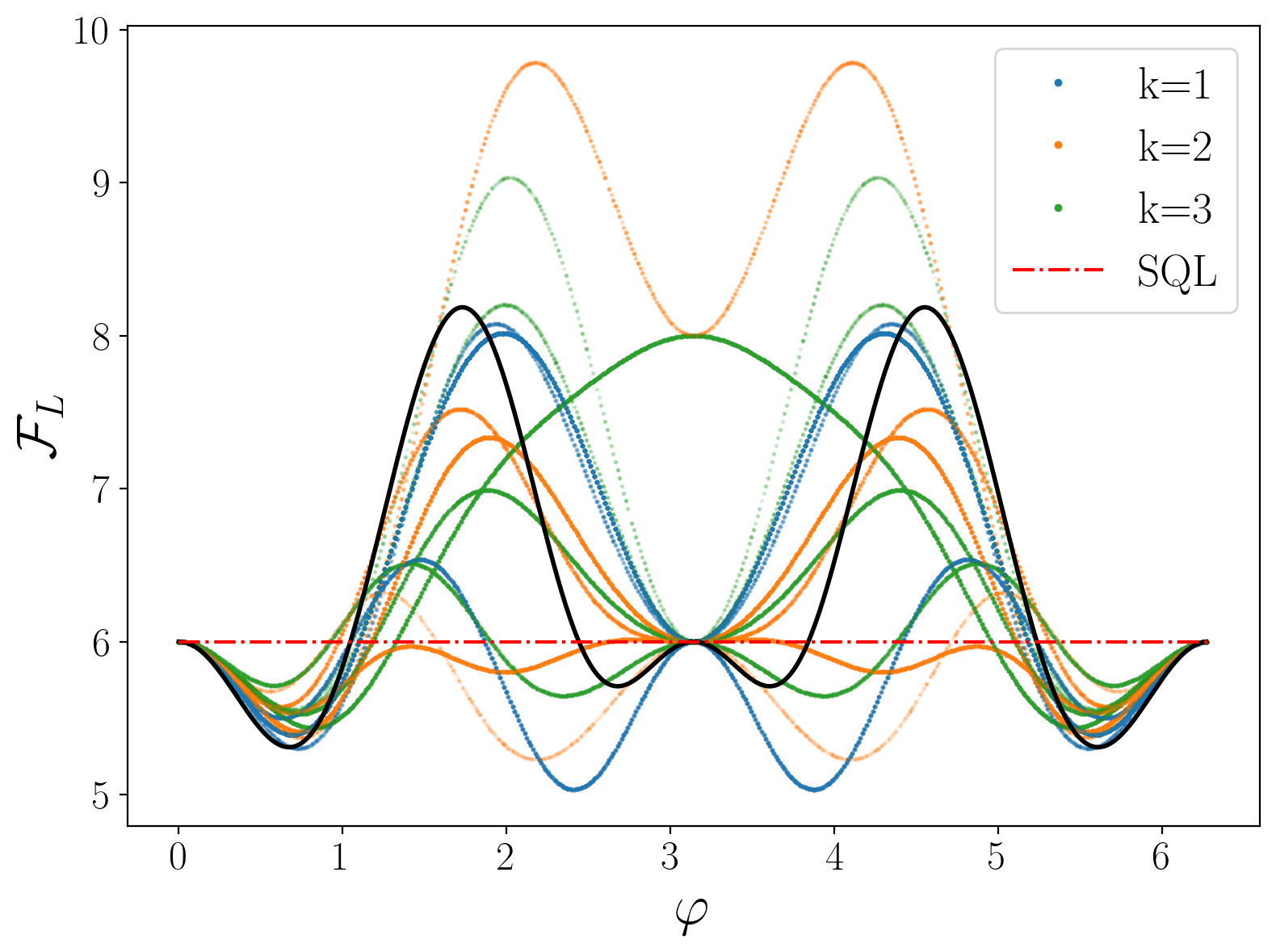}
\label{fig:ladder_edge_trajectory_y}
}
%%%%%%%%%%%%%%%%%%%%%%%%%%%%%%%%%%
\caption{Possible $\mathcal{F}$ trajectories, as a
function of $\varphi$, as we remove $k$ edges, for a 6-qubit
ladder graph. The black curve corresponds to $\mathcal{F}$
with all edges intact. Blue marks correspond to single edge
loss, orange for two, and green for three.}
\label{fig:ladder_edge_trajectory}
\end{figure}

%%%%%%%%%%%%%%%%%%%%%%%%%%%%%%%%%%%%%%%
Similar to the star and complete graph cases,
the ladder graph shows an
overall decrease in $\mathcal{F}$ with $k$, at a relatively
lower rate than the other configurations 
as shown in~FIG.~\ref{fig:ladder_edge_removal}.
However, with the removal of $k$ edges, an interesting
phenomenon takes place for the possible
$\mathcal{F}(\varphi)$ values. For
quite a few of the edge losses, ladder graph shows an
increased $\mathcal{F}$, beyond its original values, for a
significant range of $\varphi$, with the maximum achievable
$\mathcal{F}$ increasing with $k$. In this regards, though
not comparable to complete and star graphs in terms of
achievable $\mathcal{F}$, ladder graphs offers the most
amount of
resilience and even some benefit  when
the  edge loss is introduced.
The increases result from the configuration one ends up with
after losing $k$ edges. Consider the case of $k=3$ with
$\sigma_x$ for the 8-qubit Ladder: One resulting 
configuration is a set of two
3-qubit star graphs, for which we get an increased QFI
(green curves in FIG.~\ref{fig:ladder_edge_trajectory_x}
with maximum $\mathcal{F}$ at $\varphi=\pi$).
%%%%%%%%%%%%%%%%%%%%%%%%%%%%%%%%%%%%%
%%%%%%%%%%%%%%%%%%%%%%%%%%%%%%%%%%%

%%%%%%%%%%%%%%%%%%%%%%%%%%%%%%%%%%%
\subsection{Imperfect Encoding/Subsystem Weighted Graphs}
\label{subsystem}
%%%%%%%%%%%%%%%%%%%%%%%%%%%%%%%%%%%

In the preceding section, we showed that weighted 
graph probes can retain a metrological advantage despite 
missing edges or deviations in the {\it Controlled-phase}
gates.
But the imperfections or errors may also arise during the
subsequent encoding of the unknown parameter.
We now examine how such encoding errors affect the
QFI and the resulting metrological advantage.
We model the encoding errors 
as an operational limitation where only a subset of qubits 
experience the parameter encoding interaction.
We analyze the three graph configuration under two 
specific scenarios.
The first scenario explores how $\mathcal{F}$ 
depends on which qubits are included in the encoding 
subset ($m$) when total system size ($N$) is fixed. 
The second scenario investigates how adding more 
probe qubits affects performance when only a 
fixed number ($m\le N$) can be encoded.

For a fixed probe size ($N$), each of the three
configurations show a decreasing $\mathcal{F}$ with 
decrease in subset size ($m$). As for $\mathcal{F}$'s
dependence on
the subset configuration, only star and ladder graphs show
variability.

\begin{figure}[h]
    \centering
    \subfloat[$\sigma_x$ encoding]{%
        \includegraphics[width=\linewidth]{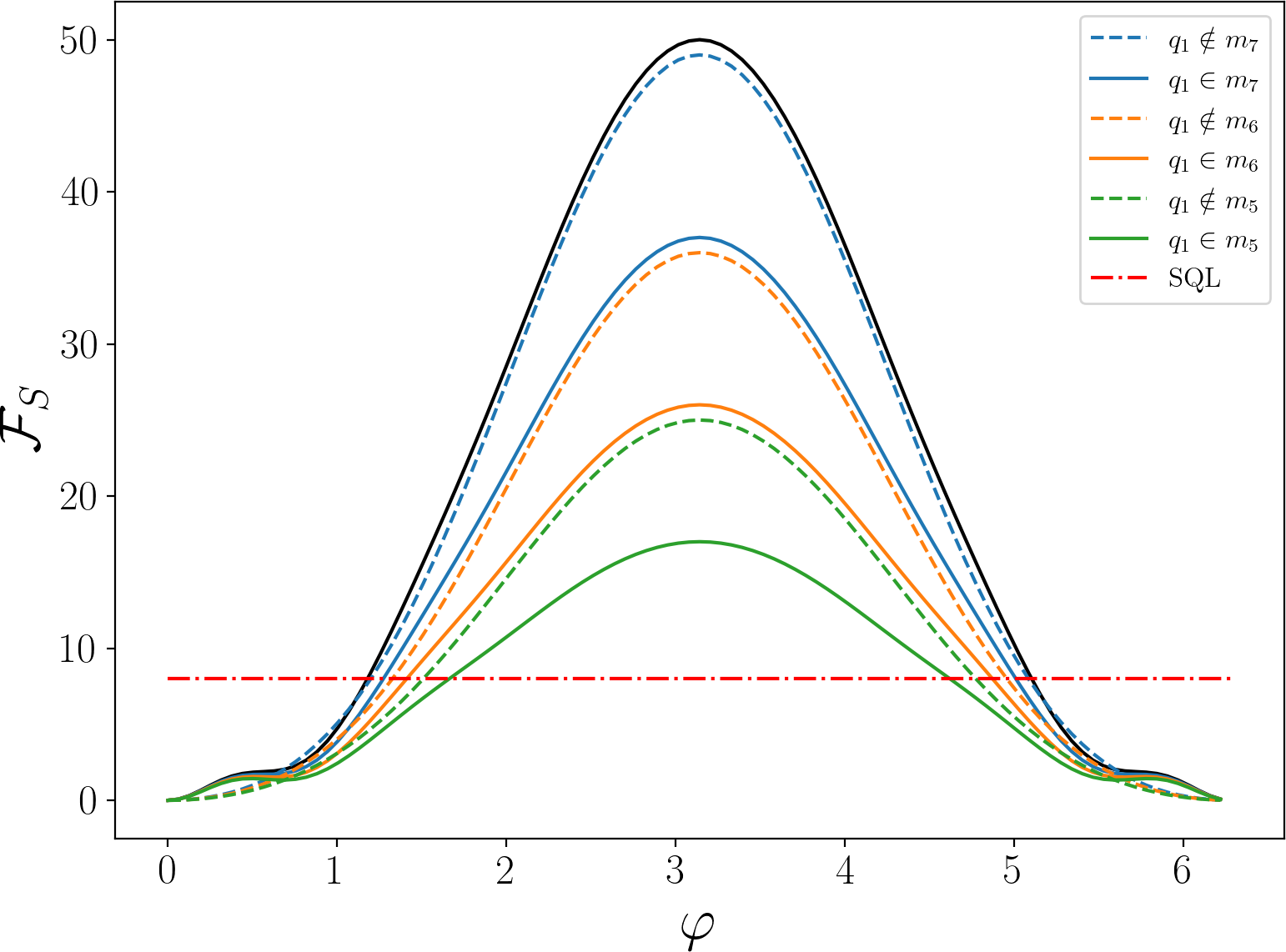}
        \label{fig:subset_Nm_star_x}
    }%

    \subfloat[$\sigma_y$ encoding]{%
        \includegraphics[width=\linewidth]{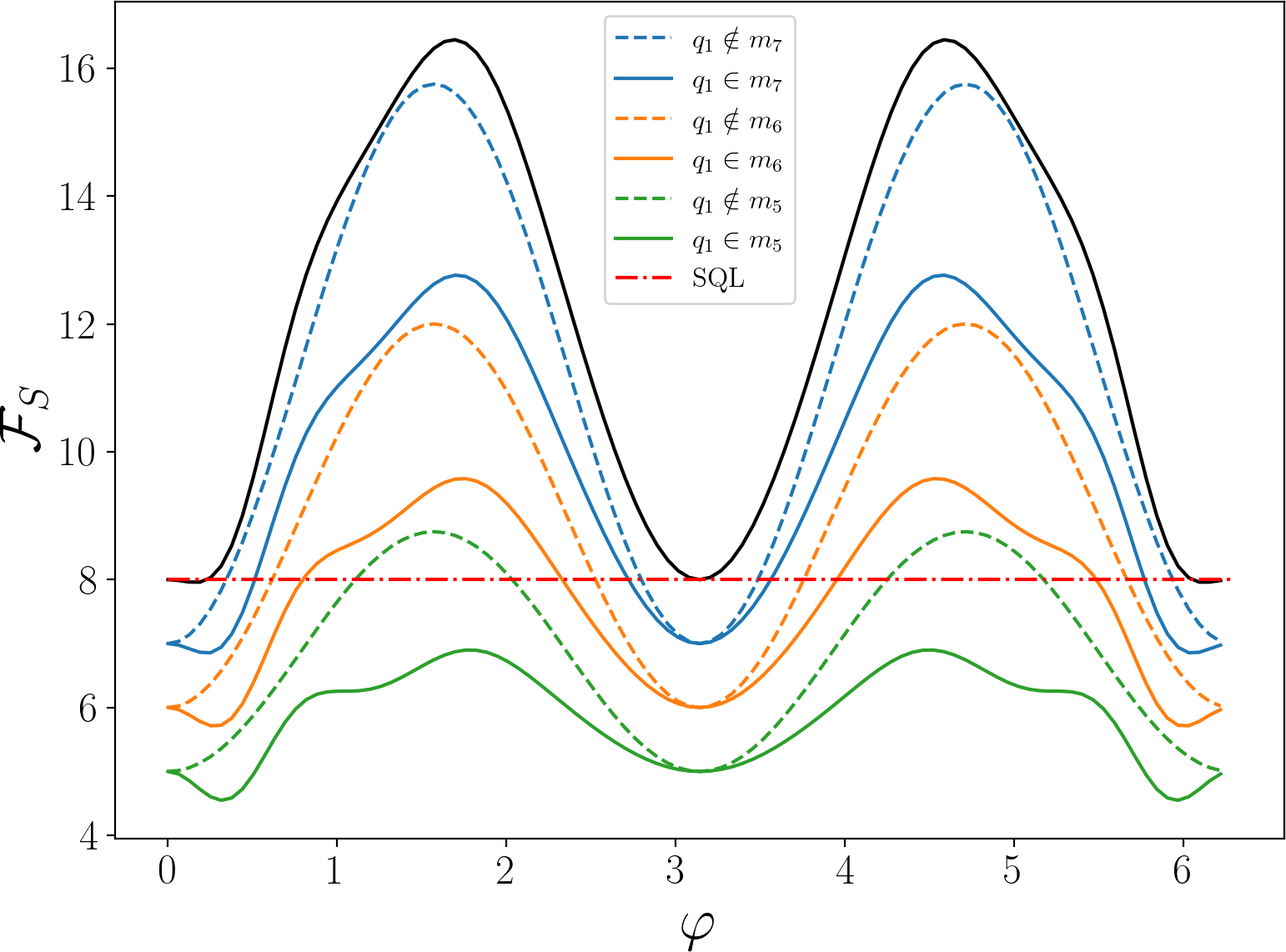}
        \label{fig:subset_Nm_star_y}
    }%

    \caption{Effect of subset configuration on $\mathcal{F}$
for 8-qubit star graph. Black curve corresponds to exposing
all 8 qubits to the encoding unitary, Blue for 7, Orange for
6, and Green for 5. With solid lines (except Black)
representing subsets that include $q_1$ and dashed line for
subsets without $q_1$.}
    \label{fig:subset_Nm_star}
\end{figure}

For the star graph, the drop depends only on whether the
central node ($q_1$) is a part of the subset or not.
Interestingly, subsets with $q_i\notin m$ $(i\neq1)$ perform
worse than subsets with $q_1\notin m$ as plotted in~FIG.~\ref{fig:subset_Nm_star}. 
 This behavior can be understood from the multipartite
entanglement structure of the star graph. By choosing the
central qubit as a control, the remaining $(N-1)$ outer
qubits can be viewed as forming a GHZ-like correlated state,
$$\ket{G_S} = \frac{1}{\sqrt{2}}
\left(\ket{0}_1\ket{+}^{\otimes N-1} +
\ket{1}_1\ket{+}_\varphi^{\otimes N-1}\right),$$ where,
$$\ket{+}_\varphi=\frac{1}{\sqrt{2}}\left(\ket{0}+e^{-i\varphi}\ket{1}\right).$$
The central qubit therefore acts as an entangling hub that
establishes correlations among all the outer qubits. These
correlations allow the encoding on one qubit to be related
to, and consequently reflected in, the collective state of
the other qubits.
 When an outer qubit $q_i$ $(i>1)$ is excluded, the encoding
no longer acts on one of the qubits participating in the
multipartite correlated structure. Consequently, part of the
entanglement-assisted sensing resource is no longer directly
accessed by the encoding, leading to a larger reduction in
QFI. In contrast, excluding the central qubit $q_1$ removes
the direct contribution of the central qubit to the
encoding, but leaves the outer-qubit subsystem and its
correlated structure intact, resulting in a smaller QFI
loss.

The complete graph, owing to the indistinguishability
between its qubits, shows no change in $\mathcal{F}$ with
subset configuration, and the resulting QFI follows the same
trends as shown by a $N-m$ qubit complete graph, 
plotted in FIG.~\ref{fig:complete_plot}.

 For ladder graph, the configuration dependence ends up
relying on the same 12 (2+10) inequivalent configurations
realized when evaluating the one and two-qubit expectations.
Depending on the relative position of the qubit(s) not being
exposed, in terms of the said 12 configurations,
$\mathcal{F}$ changes as a function of $\varphi$.

Variation of $\mathcal{F}$ for a fixed subset size $m$ with
probe size $N$ depends on whether the new qubit has a direct
connection with the qubits in the subset or not. Even in
cases with a new connection, the variation is primarily only
seen with $\varphi$, resulting in minimal increment in the
magnitude of $\mathcal{F}$ with $N$.
For star graph, only the subsets including $q_1$ show any
variation, as any increase in probe size only adds a
connection to $q_1$.
For complete graph, each addition to $N$ affects all qubits
in the subset and therefore $\mathcal{F}$ for fixed $m$
varies as a function of $\varphi$ for different $N$.
For ladder graph, the variation of $\mathcal{F}$ with
$\varphi$ for fixed $m$ is only seen if the subset includes
the first or last rung of the ladder, i.e. the 
corner-nodes. \\

%%%%%%%%%%%%%%%%%%%%%%%%%%%%%%%%%%%%%%%%%%

\section{Conclusion and Future Outlook}
\label{conclusion}

This study explores Quantum metrology using weighted graph
states, focusing on how different graph structures, edge
weights, and encoding directions affect parameter estimation
precision under both ideal and imperfect conditions. The
quantum Fisher information (QFI) serves as a theoretical
bound for the sensitivity of quantum probes to unknown
parameter. The derived analytical forms for QFI as a
function of $N$ and $\varphi$ help in understanding the
dependence of metrological sensitivity on both preparation
weight and encoding direction for large $N$.

%Graph Structure Sensitivity
Star, complete, and ladder graphs exhibit distinct
metrological sensitivities due to their inherent
connectivity patterns. 
Complete graphs show the highest QFI values with $\sigma_y$
encoding but are sensitive to variations in edge weights.
Star graphs demonstrate robustness against such variations
while achieving a good QFI for $\sigma_x$ encoding.
Ladder graphs, despite lower QFI values overall, display
resilience and even some benefit from edge removals.
%Encoding Direction
The choice of encoding direction ($\sigma_x$ or $\sigma_y$)
significantly influences the QFI across different graph
structures. 
$\sigma_x$ encoding generally yields higher QFI over a
broader range of edge weights for all three configurations
of graph states.
%, but is constrained by separable state bounds in complete 
and ladder graphs. 
The $\sigma_y$ encoding, on the other hand, though 
less optimal for a wider range of $\varphi$, 
achieves the Heisenberg limit under optimal 
circumstances and even in the worst case
scenarios yields QFI$\geq$SQL.
%Imperfect Conditions
Imperfections such as random weight removals or incomplete
qubit exposure to encoding interactions reduce QFI across
all graph structures. Star graphs are more resilient to
variations in edge weights compared to complete and ladder
graphs. Complete graphs show lower robustness against edge
loss as compared to star graph, while the ladder graphs
exhibit resilience even with significant edge removals.
%Optimal Parameter Estimation
The optimal range of $\varphi$ values for achieving maximal
QFI is limited but can be expanded, with some corresponding
QFI losses, by considering a broader range around the
$\varphi_{optimal}$ point. The trend relies heavily on the
achieved maximal QFI, with higher QFI values resulting in
tighter tolerance for $\varphi$ ranges, irrespective of
$\sigma_x$ or $\sigma_y$ encoding.

%#### Future Work
%Experimental Validation
To fully leverage theoretical findings, experimental
validation using realistic quantum systems with controlled
imperfections and noise processes is essential. Our results
will help bridge the gap between theoretical predictions and
practical implementations. We have shown how graph
structures, its imperfect preparation and encoding
strategies retain sensitivity beyond the standard quantum
limit. Our results provide a theoretical basis for this
assessment, guiding the design of graph state probes that
balance metrological sensitivity, preparation complexity,
and resilience to experimental imperfections.
While finalizing the calculations and preparing the draft
for this work, we became aware of related
work~\cite{Alexander_2026} that partially overlaps with the
results presented here. Our results are obtained
independently.

\bibliography{metrology_ref}

\appendix

\begin{widetext}
\newpage
\section{Ladder Graph Analytical Forms}\label{app:analytical_ladder}
\begin{itemize}
    \item Possible pairings for $\langle H_iH_j\rangle$
    \begin{equation*}
        \begin{cases}
            8CC_{adj} + 4CC_{sep4}, & N=4\\
            4CC_{adj} + 4CC_{sep} + 4CC_{sep6} + 8CM_{adj} + 8CM_{opp} + 2MM_{adj}, & N=6\\
            4CC_{adj} + 8CC_{sep} + 8CM_{adj} + 8CM_{opp} + 8CM_{same} + 8(N-7)CM_{far}\\
            + (3N-16)MM_{adj} + (2N-12)MM_{opp} + (2N-16)MM_{same} + (N-8)^2MM_{far}, & N\geq8\\
        \end{cases}
    \end{equation*}

    \item Single-qubit Expectations:
    \begin{equation}
        \braket{\sigma^i_x} =
        \begin{cases}
        \frac{e^{3 i \varphi}}{16} + \frac{3 e^{2 i \varphi}}{16} + \frac{3 e^{i \varphi}}{16} + \frac{1}{8} + \frac{3 e^{- i \varphi}}{16} + \frac{3 e^{- 2 i \varphi}}{16} + \frac{e^{- 3 i \varphi}}{16}, & \text{i middle node}\\
        \frac{e^{2 i \varphi}}{8} + \frac{e^{i \varphi}}{4} + \frac{1}{4} + \frac{e^{- i \varphi}}{4} + \frac{e^{- 2 i \varphi}}{8}, & \text{i corner node}\\
        \end{cases}
    \end{equation}
    \begin{equation}
        \braket{\sigma^i_y} =
        \begin{cases}
        - \frac{i e^{3 i \varphi}}{16} - \frac{3 i e^{2 i \varphi}}{16} - \frac{3 i e^{i \varphi}}{16} + \frac{3 i e^{- i \varphi}}{16} + \frac{3 i e^{- 2 i \varphi}}{16} + \frac{i e^{- 3 i \varphi}}{16}, & \text{i middle node}\\
        - \frac{i e^{2 i \varphi}}{8} - \frac{i e^{i \varphi}}{4} + \frac{i e^{- i \varphi}}{4} + \frac{i e^{- 2 i \varphi}}{8}, & \text{i corner node}\\
        \end{cases}
    \end{equation}

    \item Two-qubit Expectations $\braket{\sigma^i_x\sigma^j_x}$
    \begin{enumerate}
        \item $CC_{adj}$:
        $$\frac{e^{3 i \varphi}}{16} + \frac{e^{2 i \varphi}}{8} + \frac{3 e^{i \varphi}}{16} + \frac{1}{4} + \frac{3 e^{- i \varphi}}{16} + \frac{e^{- 2 i \varphi}}{8} + \frac{e^{- 3 i \varphi}}{16}$$  
        
        \item $CC_{sep}$:
        $$\frac{e^{4 i \varphi}}{64} + \frac{e^{3 i \varphi}}{16} + \frac{e^{2 i \varphi}}{8} + \frac{3 e^{i \varphi}}{16} + \frac{7}{32} + \frac{3 e^{- i \varphi}}{16} + \frac{e^{- 2 i \varphi}}{8} + \frac{e^{- 3 i \varphi}}{16} + \frac{e^{- 4 i \varphi}}{64}$$
        
        \item $CC_{sep6}$:
        $$\frac{e^{4 i \varphi}}{32} + \frac{e^{3 i \varphi}}{16} + \frac{e^{2 i \varphi}}{16} + \frac{3 e^{i \varphi}}{16} + \frac{5}{16} + \frac{3 e^{- i \varphi}}{16} + \frac{e^{- 2 i \varphi}}{16} + \frac{e^{- 3 i \varphi}}{16} + \frac{e^{- 4 i \varphi}}{32}$$
        
        \item $CC_{sep4}$:
        $$\frac{e^{4 i \varphi}}{16} + \frac{e^{2 i \varphi}}{8} + \frac{5}{8} + \frac{e^{- 2 i \varphi}}{8} + \frac{e^{- 4 i \varphi}}{16}$$
        
        \item $CM_{adj}$
        $$\frac{e^{4 i \varphi}}{32} + \frac{3 e^{3 i \varphi}}{32} + \frac{e^{2 i \varphi}}{8} + \frac{5 e^{i \varphi}}{32} + \frac{3}{16} + \frac{5 e^{- i \varphi}}{32} + \frac{e^{- 2 i \varphi}}{8} + \frac{3 e^{- 3 i \varphi}}{32} + \frac{e^{- 4 i \varphi}}{32}$$
        
        \item $CM_{opp}$
        $$\frac{e^{5 i \varphi}}{32} + \frac{e^{4 i \varphi}}{32} + \frac{e^{3 i \varphi}}{16} + \frac{e^{2 i \varphi}}{16} + \frac{5 e^{i \varphi}}{32} + \frac{5}{16} + \frac{5 e^{- i \varphi}}{32} + \frac{e^{- 2 i \varphi}}{16} + \frac{e^{- 3 i \varphi}}{16} + \frac{e^{- 4 i \varphi}}{32} + \frac{e^{- 5 i \varphi}}{32}$$
        
        \item $CM_{same}$
        $$\frac{e^{5 i \varphi}}{64} + \frac{3 e^{4 i \varphi}}{64} + \frac{e^{3 i \varphi}}{16} + \frac{3 e^{2 i \varphi}}{32} + \frac{11 e^{i \varphi}}{64} + \frac{7}{32} + \frac{11 e^{- i \varphi}}{64} + \frac{3 e^{- 2 i \varphi}}{32} + \frac{e^{- 3 i \varphi}}{16} + \frac{3 e^{- 4 i \varphi}}{64} + \frac{e^{- 5 i \varphi}}{64}$$
        
        \item $CM_{far}$
        $$\frac{e^{5 i \varphi}}{128} + \frac{5 e^{4 i \varphi}}{128} + \frac{11 e^{3 i \varphi}}{128} + \frac{e^{2 i \varphi}}{8} + \frac{5 e^{i \varphi}}{32} + \frac{11}{64} + \frac{5 e^{- i \varphi}}{32} + \frac{e^{- 2 i \varphi}}{8} + \frac{11 e^{- 3 i \varphi}}{128} + \frac{5 e^{- 4 i \varphi}}{128} + \frac{e^{- 5 i \varphi}}{128}$$
        
        \item $MM_{adj}$
        $$\frac{e^{5 i \varphi}}{64} + \frac{e^{4 i \varphi}}{16} + \frac{3 e^{3 i \varphi}}{32} + \frac{3 e^{2 i \varphi}}{32} + \frac{9 e^{i \varphi}}{64} + \frac{3}{16} + \frac{9 e^{- i \varphi}}{64} + \frac{3 e^{- 2 i \varphi}}{32} + \frac{3 e^{- 3 i \varphi}}{32} + \frac{e^{- 4 i \varphi}}{16} + \frac{e^{- 5 i \varphi}}{64}$$
        
        \item $MM_{opp}$
        $$\frac{e^{6 i \varphi}}{64} + \frac{e^{5 i \varphi}}{32} + \frac{3 e^{4 i \varphi}}{64} + \frac{e^{3 i \varphi}}{16} + \frac{3 e^{2 i \varphi}}{64} + \frac{5 e^{i \varphi}}{32} + \frac{9}{32} + \frac{5 e^{- i \varphi}}{32} + \frac{3 e^{- 2 i \varphi}}{64} + \frac{e^{- 3 i \varphi}}{16} + \frac{3 e^{- 4 i \varphi}}{64} + \frac{e^{- 5 i \varphi}}{32} + \frac{e^{- 6 i \varphi}}{64}$$
        
        \item $MM_{same}$
        $$\frac{e^{6 i \varphi}}{128} + \frac{e^{5 i \varphi}}{32} + \frac{7 e^{4 i \varphi}}{128} + \frac{e^{3 i \varphi}}{16} + \frac{11 e^{2 i \varphi}}{128} + \frac{5 e^{i \varphi}}{32} + \frac{13}{64} + \frac{5 e^{- i \varphi}}{32} + \frac{11 e^{- 2 i \varphi}}{128} + \frac{e^{- 3 i \varphi}}{16} + \frac{7 e^{- 4 i \varphi}}{128} + \frac{e^{- 5 i \varphi}}{32} + \frac{e^{- 6 i \varphi}}{128}$$
        
        \item $MM_{far}$
        $$\frac{e^{6 i \varphi}}{256} + \frac{3 e^{5 i \varphi}}{128} + \frac{15 e^{4 i \varphi}}{256} + \frac{11 e^{3 i \varphi}}{128} + \frac{27 e^{2 i \varphi}}{256} + \frac{9 e^{i \varphi}}{64} + \frac{21}{128} + \frac{9 e^{- i \varphi}}{64} + \frac{27 e^{- 2 i \varphi}}{256} + \frac{11 e^{- 3 i \varphi}}{128} + \frac{15 e^{- 4 i \varphi}}{256} + \frac{3 e^{- 5 i \varphi}}{128} + \frac{e^{- 6 i \varphi}}{256}$$
    \end{enumerate}

    \item Two-qubit Expectations $\braket{\sigma^i_y\sigma^j_y}$
    \begin{enumerate}
    \item $CC_{adj}$
    $$- \frac{e^{3 i \varphi}}{16} - \frac{e^{2 i \varphi}}{8} + \frac{e^{i \varphi}}{16} + \frac{1}{4} + \frac{e^{- i \varphi}}{16} - \frac{e^{- 2 i \varphi}}{8} - \frac{e^{- 3 i \varphi}}{16}$$
    \item $CC_{sep}$
    
    $$- \frac{e^{4 i \varphi}}{64} - \frac{e^{3 i \varphi}}{16} - \frac{e^{2 i \varphi}}{16} + \frac{e^{i \varphi}}{16} + \frac{5}{32} + \frac{e^{- i \varphi}}{16} - \frac{e^{- 2 i \varphi}}{16} - \frac{e^{- 3 i \varphi}}{16} - \frac{e^{- 4 i \varphi}}{64}$$
    
    \item $CC_{sep6}$:
    $$- \frac{e^{4 i \varphi}}{32} - \frac{e^{3 i \varphi}}{16} - \frac{e^{2 i \varphi}}{16} + \frac{e^{i \varphi}}{16} + \frac{3}{16} + \frac{e^{- i \varphi}}{16} - \frac{e^{- 2 i \varphi}}{16} - \frac{e^{- 3 i \varphi}}{16} - \frac{e^{- 4 i \varphi}}{32}$$
    
    \item $CC_{sep4}$:
    $$\displaystyle - \frac{e^{4 i \varphi}}{16} - \frac{e^{2 i \varphi}}{8} + \frac{3}{8} - \frac{e^{- 2 i \varphi}}{8} - \frac{e^{- 4 i \varphi}}{16}$$
    
    \item $CM_{adj}$
    $$- \frac{e^{4 i \varphi}}{32} - \frac{3 e^{3 i \varphi}}{32} - \frac{e^{2 i \varphi}}{16} + \frac{3 e^{i \varphi}}{32} + \frac{3}{16} + \frac{3 e^{- i \varphi}}{32} - \frac{e^{- 2 i \varphi}}{16} - \frac{3 e^{- 3 i \varphi}}{32} - \frac{e^{- 4 i \varphi}}{32}$$
    
    \item $CM_{opp}$
    $$- \frac{e^{5 i \varphi}}{32} - \frac{e^{4 i \varphi}}{32} - \frac{e^{3 i \varphi}}{16} - \frac{e^{2 i \varphi}}{16} + \frac{3 e^{i \varphi}}{32} + \frac{3}{16} + \frac{3 e^{- i \varphi}}{32} - \frac{e^{- 2 i \varphi}}{16} - \frac{e^{- 3 i \varphi}}{16} - \frac{e^{- 4 i \varphi}}{32} - \frac{e^{- 5 i \varphi}}{32}$$
    
    \item $CM_{same}$
    $$- \frac{e^{5 i \varphi}}{64} - \frac{3 e^{4 i \varphi}}{64} - \frac{e^{3 i \varphi}}{16} - \frac{e^{2 i \varphi}}{32} + \frac{5 e^{i \varphi}}{64} + \frac{5}{32} + \frac{5 e^{- i \varphi}}{64} - \frac{e^{- 2 i \varphi}}{32} - \frac{e^{- 3 i \varphi}}{16} - \frac{3 e^{- 4 i \varphi}}{64} - \frac{e^{- 5 i \varphi}}{64}$$
    
    \item $CM_{far}$
    $$- \frac{e^{5 i \varphi}}{128} - \frac{5 e^{4 i \varphi}}{128} - \frac{9 e^{3 i \varphi}}{128} - \frac{e^{2 i \varphi}}{32} + \frac{5 e^{i \varphi}}{64} + \frac{9}{64} + \frac{5 e^{- i \varphi}}{64} - \frac{e^{- 2 i \varphi}}{32} - \frac{9 e^{- 3 i \varphi}}{128} - \frac{5 e^{- 4 i \varphi}}{128} - \frac{e^{- 5 i \varphi}}{128}$$
    
    \item $MM_{adj}$
    $$- \frac{e^{5 i \varphi}}{64} - \frac{e^{4 i \varphi}}{16} - \frac{3 e^{3 i \varphi}}{32} - \frac{e^{2 i \varphi}}{32} + \frac{7 e^{i \varphi}}{64} + \frac{3}{16} + \frac{7 e^{- i \varphi}}{64} - \frac{e^{- 2 i \varphi}}{32} - \frac{3 e^{- 3 i \varphi}}{32} - \frac{e^{- 4 i \varphi}}{16} - \frac{e^{- 5 i \varphi}}{64}$$
    
    \item $MM_{opp}$
    $$- \frac{e^{6 i \varphi}}{64} - \frac{e^{5 i \varphi}}{32} - \frac{3 e^{4 i \varphi}}{64} - \frac{e^{3 i \varphi}}{16} - \frac{3 e^{2 i \varphi}}{64} + \frac{3 e^{i \varphi}}{32} + \frac{7}{32} + \frac{3 e^{- i \varphi}}{32} - \frac{3 e^{- 2 i \varphi}}{64} - \frac{e^{- 3 i \varphi}}{16} - \frac{3 e^{- 4 i \varphi}}{64} - \frac{e^{- 5 i \varphi}}{32} - \frac{e^{- 6 i \varphi}}{64}$$
    
    \item $MM_{same}$
    $$- \frac{e^{6 i \varphi}}{128} - \frac{e^{5 i \varphi}}{32} - \frac{7 e^{4 i \varphi}}{128} - \frac{e^{3 i \varphi}}{16} - \frac{3 e^{2 i \varphi}}{128} + \frac{3 e^{i \varphi}}{32} + \frac{11}{64} + \frac{3 e^{- i \varphi}}{32} - \frac{3 e^{- 2 i \varphi}}{128} - \frac{e^{- 3 i \varphi}}{16} - \frac{7 e^{- 4 i \varphi}}{128} - \frac{e^{- 5 i \varphi}}{32} - \frac{e^{- 6 i \varphi}}{128}$$
    
    \item $MM_{far}$
    $$- \frac{e^{6 i \varphi}}{256} - \frac{3 e^{5 i \varphi}}{128} - \frac{15 e^{4 i \varphi}}{256} - \frac{9 e^{3 i \varphi}}{128} - \frac{3 e^{2 i \varphi}}{256} + \frac{3 e^{i \varphi}}{32} + \frac{19}{128} + \frac{3 e^{- i \varphi}}{32} - \frac{3 e^{- 2 i \varphi}}{256} - \frac{9 e^{- 3 i \varphi}}{128} - \frac{15 e^{- 4 i \varphi}}{256} - \frac{3 e^{- 5 i \varphi}}{128} - \frac{e^{- 6 i \varphi}}{256}$$
    \end{enumerate}
\end{itemize}

\end{widetext}
\end{document}